\pdfoutput=1
\documentclass[aps,pre,reprint,superscriptaddress,nofootinbib,floatfix]{revtex4-2}

\usepackage{amsmath,amssymb,amsthm}
\usepackage{graphicx}
\usepackage{booktabs}
\usepackage{dsfont}
\usepackage[dvipsnames]{xcolor}
\usepackage[colorlinks=true,linkcolor=NavyBlue,citecolor=NavyBlue,urlcolor=NavyBlue]{hyperref}

\newtheorem{theorem}{Theorem}
\newtheorem{proposition}[theorem]{Proposition}
\newtheorem{lemma}[theorem]{Lemma}
\newtheorem{corollary}[theorem]{Corollary}
\theoremstyle{definition}
\newtheorem{definition}[theorem]{Definition}

\newcommand{\R}{\mathbb{R}}
\newcommand{\Z}{\mathbb{Z}}
\newcommand{\E}{\mathbb{E}}
\newcommand{\Prob}{\mathbb{P}}
\newcommand{\Var}{\operatorname{Var}}
\newcommand{\tr}{\operatorname{tr}}
\newcommand{\x}{\mathbf{x}}
\newcommand{\y}{\mathbf{y}}
\newcommand{\q}{\mathbf{q}}
\newcommand{\vv}{\mathbf{v}}
\newcommand{\uu}{\mathbf{u}}
\newcommand{\cc}{\mathbf{c}}
\newcommand{\av}{\mathbf{a}}
\newcommand{\ez}{\mathbf{e}_3}
\newcommand{\hcp}{\mathcal{H}}
\newcommand{\fcc}{\mathcal{F}}
\newcommand{\clu}{\mathcal{C}}
\newcommand{\Id}{\mathds{1}}
\begin{document}
\title{Defects in overconstrained crystals make strictly jammed saturated packings of identical spheres nonhyperuniform}

\author{Michael Andreas Klatt}
\email{michael.klatt@dlr.de}
\affiliation{German Aerospace Center (DLR), Institute for AI Safety and Security, Wilhelm-Runge-Str.~10, 89081 Ulm, Germany}
\affiliation{German Aerospace Center (DLR), Institute for Frontier Materials on Earth and in Space, Functional, Granular, and Composite Materials, 51170 Cologne, Germany}
\affiliation{Department of Physics, Ludwig-Maximilians-Universit\"at M\"unchen, Schellingstr.~4, 80799 Munich, Germany}

\author{Antonio Acuaviva}
\email{a.acuaviva@lancaster.ac.uk}
\affiliation{School of Mathematical Sciences, Lancaster University, Lancaster, United Kingdom}

\author{Enrique Rozas Garc\'ia}
\email{enrique.rozas.garcia@physics.gu.se}
\affiliation{Department of Physics, University of Gothenburg, Gothenburg, Sweden}

\author{Salvatore Torquato}
\email{torquato@princeton.edu}
\affiliation{Department of Chemistry, Princeton University, Princeton, New Jersey 08544, USA}
\affiliation{Department of Physics, Princeton University, Princeton, New Jersey 08544, USA}
\affiliation{Princeton Institute of Materials, Princeton University, Princeton, New Jersey 08544, USA}
\affiliation{Program in Applied and Computational Mathematics, Princeton University, Princeton, New Jersey 08544, USA}

\date{December 18, 2026}

\begin{abstract}
Torquato and Stillinger conjectured in 2003 that every strictly jammed saturated infinite packing of identical spheres is hyperuniform. Here we provide counterexamples via defects in overconstrained crystals (i.e., with more contacts than needed for rigidity). For example, in the hexagonal close-packed crystal, three mutually touching spheres of one layer can be replaced by a single sphere at the adjacent vacant site. This local defect keeps the packing saturated and strictly jammed. Placing such defects independently at random on a lattice of sites more than two sphere diameters apart yields packings whose number fluctuations grow like the volume. The separation bound is sharp. To make strict jamming meaningful for infinite, nonperiodic packings, we introduce a translation-invariant formulation. For periodic packings it implies strict jamming for every choice of periodic cell, and for disks in the plane it is strictly stronger. Every periodic approximant of our packings is strictly jammed as well. The same mechanism, two mechanically compatible fillings with unequal particle numbers on a common backbone, also works in the face-centered cubic crystal and for disks in the plane. All our examples are crystals with defects and are thus consistent with the refined conjecture restricted to defect-free packings.
\end{abstract}

\maketitle

\section{Introduction}
\label{sec:intro}

A point pattern is hyperuniform if its density fluctuations on large scales are anomalously suppressed: the number variance in a window grows more slowly than the window volume, or equivalently the structure factor vanishes at zero wave number~\cite{TorquatoStillinger2003,Torquato2018}. Crystals, quasicrystals and special disordered systems have this property. Jammed hard-particle packings play a central role among the disordered candidates. In the paper that introduced the concept, Torquato and Stillinger conjectured~\cite{TorquatoStillinger2003,Torquato2018,Torquato2026} that \emph{any strictly jammed saturated infinite packing of identical spheres is hyperuniform}. The conjecture concerns packings in $d$-dimensional Euclidean space $\R^d$, and so does this paper.

The two hypotheses exclude different sources of large-scale density fluctuations. A packing is strictly jammed if no collective motion of the spheres can unjam it, not even one combined with a volume-nonincreasing deformation of the whole packing~\cite{TorquatoStillinger2001,DonevJAP2004}; this excludes rattlers and collective or shear instabilities. Saturation, the absence of any hole large enough for a further sphere, excludes vacancies: removing spheres at random from a crystal while avoiding certain vacancy clusters can preserve strict jamming~\cite{StillingerSakaiTorquato2003}, and uncorrelated vacancies give volume-order fluctuations~\cite{KimTorquato2018}, but vacancies leave holes. Conversely, saturated packings made by random sequential addition are not jammed and, by numerical evidence, not hyperuniform~\cite{TorquatoUcheStillinger2006,ZhangTorquato2013}.

\begin{figure}[!t]
\centering
\includegraphics[width=\columnwidth]{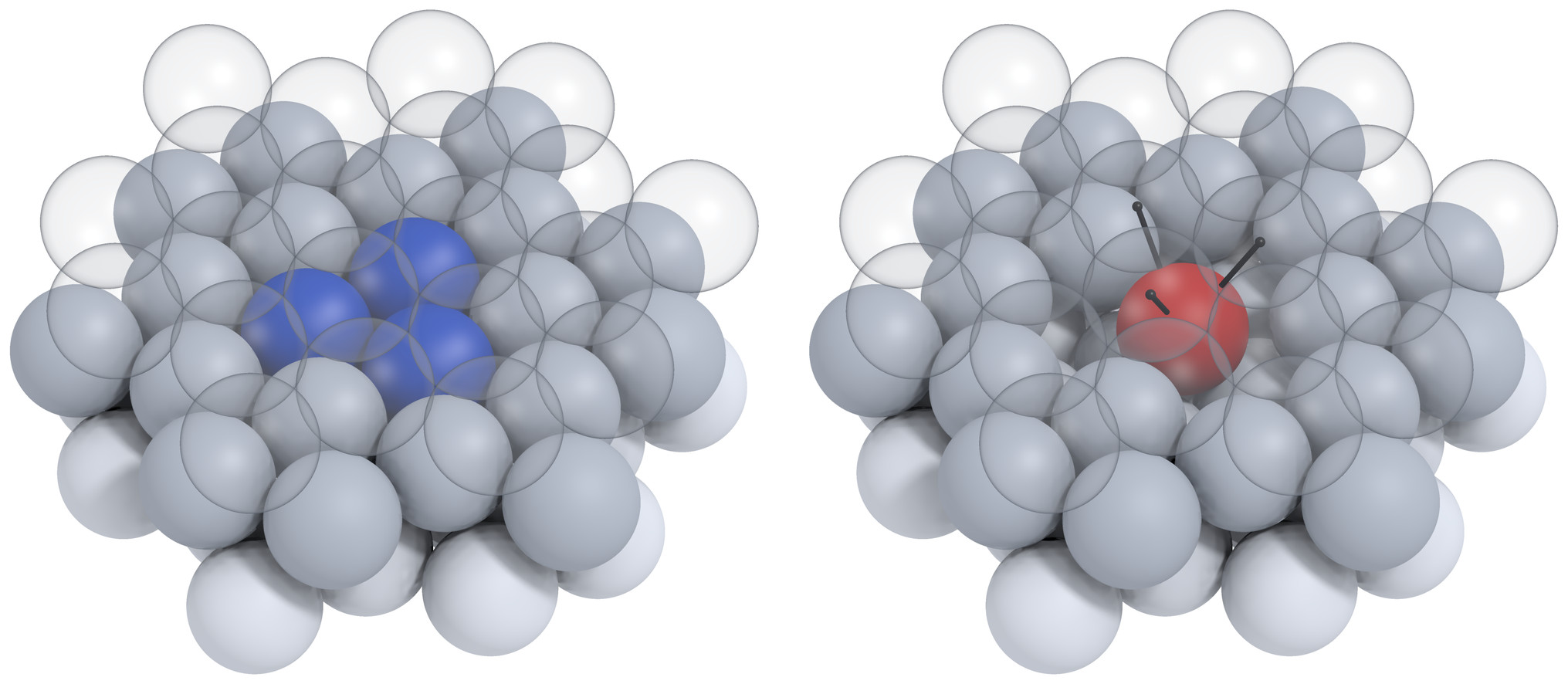}
\caption{The hcp swap in three consecutive close-packed layers; the top layer is drawn as transparent shells. Left: hcp, with three mutually touching spheres of the middle layer in blue. Right: these three are removed, and a single sphere (red) is inserted at the vacant $C$ site at their center, in the same plane. Rods mark its three contacts with the layer above; the three contacts with the layer below are hidden.}
\label{fig:plug}
\end{figure}

The evidence for the conjecture comes from maximally random jammed (MRJ) packings~\cite{TorquatoTruskettDebenedetti2000}. Simulations of up to a million spheres are consistent with hyperuniformity~\cite{Donev2005}, tests are delicate because rattlers and residual collective motions produce apparent deviations~\cite{Atkinson2016}, and carefully prepared MRJ states in three to five dimensions support it~\cite{Maher2023}. A random-organization model whose densest critical point matches random close packing is hyperuniform at criticality~\cite{Wilken2021}, and correlations of weak forces and of contact numbers in jammed sphere packings decay anomalously at long range, in support of hyperuniformity~\cite{RissoneCorwinParisi2021}. In 2021 one of us noted that saturation may not exclude every type of defect, with dislocations as an example, and refined the conjecture to strictly jammed packings that are \emph{defect-free}~\cite{Torquato2021}.

Here we show that the 2003 statement is false as it stands, by explicit defects that saturation does not exclude. The simplest one lives in the hexagonal close-packed (hcp) crystal (see Fig.~\ref{fig:plug}): three mutually touching spheres of one layer are removed and one sphere is inserted at the vacant site at their center, in the same layer plane. We call this exchange a \emph{swap}. The inserted sphere blocks all three vacated sites and is held by six contacts. Two spheres are lost per swap. An array of swaps is saturated and strictly jammed provided distinct swaps are more than two diameters apart; at distance two the statement fails. Swaps made independently at random on a lattice of such sites give a number variance proportional to the volume.

Each of our defects removes more contacts than degrees of freedom: the hcp swap removes $27$ contacts and two spheres, that is, six degrees of freedom, a deficit of $21$. For defects of this kind, overconstraint is necessary. In an isostatic packing no contact is redundant~\cite{Moukarzel1998,TkachenkoWitten1999,Roux2000,DonevTorquatoStillinger2005PRE}, and a local change with such a deficit opens floppy modes. Redundant contacts pay for the defect, $21$ of them for every swap, so that a finite density of defects requires a host with a mean contact number strictly above the isostatic value; see Appendix~\ref{app:budget}.

We highlight three points in particular. First, strict jamming is defined for finite or periodic packings, and a random swap array is neither. We therefore define translation-invariant strict jamming for statistically homogeneous packings: the packing must resist every motion that, like the packing itself, looks statistically the same everywhere, and not only motions with a prescribed period; see Sec.~\ref{sec:defs}. Applied to a periodic packing, this implies strict jamming for every choice of the periodic unit cell, and for disks in the plane it is strictly stronger. Our arrays satisfy it, and each of their periodic approximants is strictly jammed for every cell; see Theorem~\ref{thm:hcp}. Second, the mechanism is general: it applies whenever a packing has a common backbone with two fillings that contain different numbers of particles and can be chosen independently, such that every choice gives a saturated, rigid and stress-bearing packing; see Sec.~\ref{sec:mechanism}. Besides the hcp swap, we provide swaps in the face-centered cubic (fcc) crystal and in a packing of disks in the plane; see Secs.~\ref{sec:hcp} and \ref{sec:other}. Third, all examples are crystals with defects. They are therefore consistent with the refined conjecture of Ref.~\cite{Torquato2021}, whose content now rests on the meaning of ``defect-free''. For the refined conjecture to retain its content for disordered packings, this notion should also apply to idealized disordered jammed states, such as MRJ packings; see Sec.~\ref{sec:consequences}. Proofs, exact certificates and numerical checks are in the appendices.

\section{Definitions}
\label{sec:defs}

Throughout, spheres have unit diameter. A packing is a set $X\subset\R^d$ of centers with mutual distances at least $1$~\cite{ConwaySloane1999,Zong1999,Torquato2002,TorquatoStillinger2010,Torquato2026}; pairs of spheres whose centers are at distance $1$ are in contact, $\x\sim\y$. A packing is \emph{saturated} if every point of space is closer than $1$ to some center. A random packing is \emph{statistically homogeneous} (stationary or translation invariant in the mathematical literature) if its probability distribution does not change under translations~\cite{LachiezeRey2025}.

\emph{Hyperuniformity.} A statistically homogeneous packing with number density $\rho$ is hyperuniform if the number variance in balls $B_R$ of radius $R$ grows more slowly than their volume,
\begin{equation}
\sigma_N^2(R)=\Var N(B_R)=o(R^d).
\label{eq:hu}
\end{equation}
In Fourier space, this translates to the vanishing of the structure factor at the origin,
\begin{equation}
S(0)=\lim_{k\to0}S(k)=0,
\label{eq:hufourier}
\end{equation}
because $\sigma_N^2(R)/(\rho|B_R|)\to S(0)$ as $R\to\infty$ for ergodic packings whose structure factor has, near the origin, a density that is continuous there~\cite{Torquato2018}; Bragg peaks away from the origin add only a surface term. This holds for the independent swaps of Theorem~\ref{thm:variance}; see Appendix~\ref{app:variance}. Ergodic refers to space, not time: averages over translations of a single realization, in a growing region, equal ensemble averages almost surely, so one large sample represents the ensemble. The values of $S(0)$ stated below are limits of $\sigma_N^2(R)/(\rho|B_R|)$. For a single packing, $\sigma_N^2(R)$ is the variance over window positions drawn uniformly from a region that grows to the whole space. For the ergodic ensembles below the two agree for almost every realization and all $R$.

\emph{Saturation and jamming.} A saturated packing is a Delone (or Delaunay) set~\cite{BaakeGrimm2013}: its centers are uniformly discrete, and every ball of radius $1$ contains one. Saturation alone does not jam a packing. In random sequential addition (RSA)~\cite{TorquatoUcheStillinger2006,ZhangTorquato2013}, each new sphere lands at distance exactly $1$ from another with probability zero, so in a saturated RSA packing no two spheres touch and every sphere can move. The jamming categories therefore need care.

\begin{figure*}[t]
\centering
\begin{minipage}[t]{0.29\textwidth}\centering
\includegraphics[width=\linewidth]{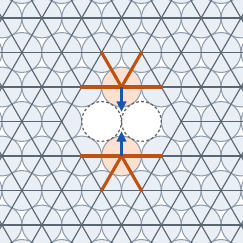}\\[3pt]
\parbox[t]{\linewidth}{\raggedright\small(a) \emph{Locally jammed.} Unjams if one sphere can move while all others are fixed.}
\end{minipage}\hfill
\begin{minipage}[t]{0.29\textwidth}\centering
\includegraphics[width=\linewidth]{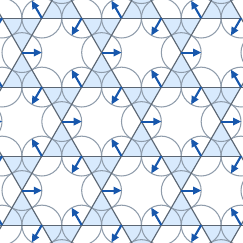}\\[3pt]
\parbox[t]{\linewidth}{\raggedright\small(b) \emph{Collectively jammed.} Unjams if a group of spheres can move together in a fixed periodic cell.}
\end{minipage}\hfill
\begin{minipage}[t]{0.29\textwidth}\centering
\includegraphics[width=\linewidth]{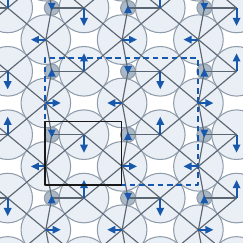}\\[3pt]
\parbox[t]{\linewidth}{\raggedright\small(c) \emph{Strictly jammed for every cell.} Unjams if the spheres can move while a periodic cell, of any size, deforms without gain in volume.}
\end{minipage}\\[8pt]
\includegraphics[width=\textwidth]{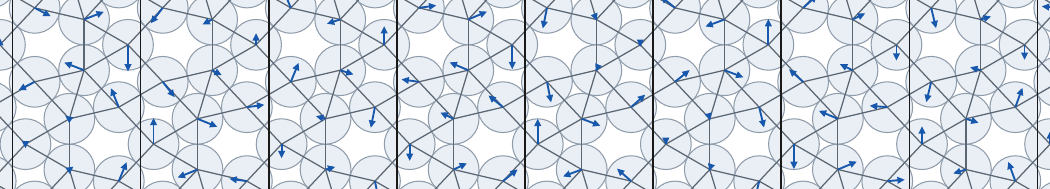}\\[-1pt]
\includegraphics[width=\textwidth]{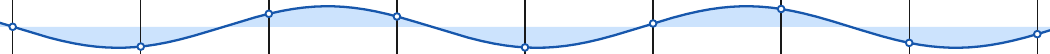}\\[3pt]
\parbox[t]{\textwidth}{\raggedright\small(d) \emph{Translation-invariant strict jamming.} Unjams if the spheres can move, together with a uniform strain without gain in volume, such that the joint probability distribution of the packing and its motion is invariant under translations. No periodic cell is needed.}
\caption{Four notions of jamming in order of increasing strength, and the motions that they test. Each panel shows a packing of disks that passes the tests before it and unjams in its own; lines are contacts and arrows are velocities. (a) Triangular lattice with two adjacent vacancies: the two orange disks have all their contacts on one side. (b) Kagome packing: every disk is caged, but the triangles can rotate in alternating directions. (c) A packing of two disk sizes that is strictly jammed in its own cell (solid) and flexes in the cell of $2\times2$ periods (dashed). (d) The ten-disk packing $P_{10}$ of Appendix~\ref{app:defs}, which is strictly jammed for every cell. Vertical lines are cell boundaries. Its floppy mode has a wavelength of $3.27$ cells (curve), so the pattern of arrows never repeats and fits no periodic cell. All examples are computed to first order; (d) is certified in exact arithmetic.}
\label{fig:notions}
\end{figure*}

\emph{Jamming categories.} A packing is jammed if every admissible motion is trivial, that is, a rigid-body motion: all spheres move by one common rotation and translation. The categories differ only in which motions are put to the test (see Fig.~\ref{fig:notions}), and each implies those before it~\cite{TorquatoStillinger2001,DonevJAP2004,DonevJCP2004}. For a finite packing in a container, or a periodic packing in its cell, the packing is \emph{locally jammed} if no single sphere can move while the others are fixed, \emph{collectively jammed} if no subset can move at fixed boundary, and \emph{strictly jammed} if in addition no volume-nonincreasing deformation of the boundary, here of the period lattice, allows a motion. A strictly jammed packing thus resists shear as well as compression. To first order, a motion consists of velocities $\vv_\x$ and a uniform velocity gradient $G$ of the lattice, with contact opening rates
\begin{equation}
f_{\x\y}=\big(\vv_\y-\vv_\x+G(\y-\x)\big)\cdot(\y-\x).
\label{eq:rates}
\end{equation}
It is \emph{admissible} if $f_{\x\y}\ge0$ on all contacts and $\tr G\le0$, and \emph{trivial} if $\vv$ is constant and $G$ antisymmetric, the velocities of a rigid-body motion. A periodic packing whose admissible first-order motions are all trivial is strictly jammed, also against finite motions~\cite{Connelly2008,ConnellyShenSmith2014}. The result depends on the choice of cell~\cite{DonevJAP2004}, because a larger cell admits longer wavelengths. We call a periodic packing \emph{strictly jammed for every cell} if this holds for every lattice of periods; this is consistent strict jamming in the sense of Ref.~\cite{ConnellyShenSmith2014}.
Packings that are strictly jammed in one cell but not for every cell are known for two disk sizes [see Fig.~\ref{fig:notions}(c)] and for equal spheres in three dimensions~\cite{ConnellyShenSmith2014}; the lattice packings classified in Refs.~\cite{TorquatoStillinger2001,DonevJAP2004} that are not strictly jammed fail already in their smallest cell (see Appendix~\ref{app:walls}).

\emph{Infinite packings.} Without a restriction on the motions every infinite packing unjams: all spheres on one side of a plane can be translated away from it, or the packing can be expanded about a point as in Ref.~\cite{ConnellyShenSmith2014}. The first motion needs a preferred plane, the second increases the volume. Bounded displacements are not the right restriction; see Appendix~\ref{app:defs}. In a periodic cell the velocity field is periodic, which excludes the first, and the volume of the cell may not grow, which excludes the second. For a statistically homogeneous packing the counterpart of periodicity is translation invariance of the joint distribution of packing and motion.

Jamming is a statement about finite motions. In a periodic cell its first-order form implies jamming against finite motions~\cite{ConnellyShenSmith2014}; for infinite packings this step is not automatic~\cite{KastisPower2021,Power2022}. We therefore define both forms and prove both for our packings; see Theorems~\ref{thm:stationary}, \ref{thm:finite} and \ref{thm:hcp} and Sec.~\ref{sec:other}.

\begin{definition}[Translation-invariant strict jamming]
\label{def:stationary}
Let $X$ be a statistically homogeneous packing. A motion of $X$ is \emph{translation invariant} if the packing and its motion are jointly invariant in law under translations, i.e., their joint probability distribution does not change when both are translated. For a single packing, admissible and trivial motions are defined above; a motion of $X$ is called admissible or trivial if it has this property with probability one.

\textup{(a)} \emph{First order.} $X$ is \emph{translation-invariantly strictly jammed to first order} if every admissible translation-invariant first-order motion $(\vv,G)$ with finite mean speed of the typical sphere, $\E^0|\vv_0|<\infty$, is trivial.

\textup{(b)} \emph{Finite motions.} A translation-invariant finite motion of $X$ is a family $X_t=\{A(t)\x+\uu_\x(t)\}_{\x\in X}$, $t\in[0,1]$, of packings with $A(0)=\Id$, $\uu(0)=0$ and $\det A(t)\le1$, such that $X$ and $(\uu(t),A(t))$ are jointly invariant in law under translations for every $t$ and the motion is uniformly continuous in time with a deterministic modulus $m$: $\sup_\x|\uu_\x(t)-\uu_\x(s)|$ and $|A(t)-A(s)|$ are at most $m(|t-s|)$, with $m(r)\to0$ as $r\to0$. $X$ is \emph{translation-invariantly strictly jammed against finite motions} if every such motion is trivial, i.e., for every $t$, $A(t)$ is a rotation and $\uu_\x(t)$ is the same for all spheres.
\end{definition}

The finite mean speed in part (a), where $\E^0$ denotes the average over the spheres (the Palm expectation~\cite{DaleyVereJones2008}), is a technical condition; it holds for all bounded velocities, in particular for all periodic ones. In part (b), every motion whose speeds and deformation rate are bounded by a constant has such a modulus. The restriction is the uniform modulus, not the speed; see Appendix~\ref{app:korn}. Motions without a uniform modulus are not considered here.

A crystal, or any periodic packing, becomes statistically homogeneous once its origin is chosen uniformly at random. Its periodic motions, for any period lattice, are then translation invariant. Hence:

\begin{proposition}
\label{prop:implies}
A periodic packing that is translation-invariantly strictly jammed to first order is strictly jammed for every cell.
\end{proposition}

In terms of wave vectors, one cell tests the motions with the periods of that cell, all cells together reach every commensurate wave vector, and translation-invariant strict jamming admits all wave vectors. The converse of Proposition~\ref{prop:implies} therefore fails for disks in the plane: the periodic packing of ten disks per cell in Fig.~\ref{fig:notions}(d) is strictly jammed for every cell but has a floppy mode at an incommensurate wave vector, a bounded quasiperiodic motion; see Appendix~\ref{app:defs}. Whether the converse fails for spheres in three dimensions is open.

\emph{Hard walls.} The jamming categories were originally introduced for containers with impenetrable walls~\cite{TorquatoStillinger2001}. Periodic boundary conditions are less confining: the simple cubic packing is collectively jammed between rigid walls but only locally jammed under periodic boundary conditions~\cite{TorquatoStillinger2001}. Two facts make this general; see Appendix~\ref{app:walls}. A flat wall acts as a mirror, so a packing in a rectangular box has exactly the mirror-symmetric motions of a periodic packing. And in an infinite packing the surrounding spheres serve as walls, an effective container of fixed spheres~\cite{DonevJCP2004}; a motion of finitely many spheres between fixed neighbors can then be repeated in every period cell, or at random places. Hence a packing that is strictly jammed for every cell, or translation-invariantly strictly jammed to first order, is collectively jammed in every such container, and a periodic one is also strictly jammed, with walls that deform, in every container of many period cells that has few contacts with its walls per cell; see Proposition~\ref{prop:walls}. The converse fails: the square, simple cubic, and kagome packings are jammed in every container, yet none is collectively jammed for every cell. For an infinite packing, hard walls thus give a weaker reading of jamming than periodic cells, and our packings satisfy it as well.

The conjecture of Torquato and Stillinger~\cite{TorquatoStillinger2003} concerns infinite packings, and their notion of strict jamming~\cite{TorquatoStillinger2001,DonevJAP2004} excludes all global volume-nonincreasing deformations. We therefore take the strongest of these notions, translation-invariant strict jamming (see Definition~\ref{def:stationary}), as the intended one.

\section{Mechanism}
\label{sec:mechanism}

All constructions have the same structure. A crystal contains a set of \emph{swap sites}. At each site a finite group of spheres can be arranged in two ways, a \emph{dense filling} with more and a \emph{sparse filling} with fewer spheres; $\Delta N>0$ is the difference of their particle numbers. A \emph{swap} exchanges the dense filling of a site for the sparse one, and we call the site \emph{swapped}. An \emph{assignment} is a choice of the set $Q$ of swapped sites. A random assignment is called statistically homogeneous if its distribution is invariant under a lattice of periods of the crystal; the packing, shifted by a uniform random vector in a cell of that lattice, is then statistically homogeneous. A swap is a choice made in the construction, not a motion: every realization is jammed. The spheres that are present in every assignment form the \emph{backbone}. For every assignment allowed by the construction we establish the following properties.

(S) \emph{Saturation.} Every point of space is closer than $1$ to some center, so that no further sphere fits.

(F) \emph{Force balance.} There are weights $\omega_{\x\y}$ on the contacts, bounded above and below by positive constants (for a random packing, given by a rule that commutes with translations), with zero net force $\sum_{\y\sim\x}\omega_{\x\y}(\y-\x)$ on every sphere and isotropic mean stress: $\sum\omega_{\x\y}(\y-\x)\otimes(\y-\x)$, summed over the contacts in a large region, equals $c\,\Id$ times the volume of the region, up to a surface term, with $c>0$.

(R) \emph{Bar rigidity.} The only velocity fields that keep all contact lengths fixed to first order, $(\uu_\y-\uu_\x)\cdot(\y-\x)=0$ (\emph{bar flexes}), are the velocities of rigid-body motions, $\uu_\x=W\x+\cc$ with $W$ antisymmetric.

(K) \emph{Quantitative rigidity} (for statistically homogeneous assignments). For every translation-invariant displacement field combined with a uniform strain (a symmetric matrix), the mean square of the relative displacements of touching spheres, strain included, is at most a constant $K$ times the mean square of the first-order changes of their contact lengths; see Eq.~\eqref{eq:korn} in Appendix~\ref{app:korn}. Neighboring spheres cannot move relative to each other without changing contact lengths by a comparable amount. This is a discrete Korn inequality~\cite{Korn1909,Horgan1995,BerezhnyyBerlyand2006,MartinssonBabuska2007,SchmidtSteinbach2022}.

Properties (F) and (R) give strict jamming by the standard duality between stresses and motions~\cite{RothWhiteley1981,Connelly2008,ConnellyShenSmith2014}. Multiply the opening rates~\eqref{eq:rates} of an admissible motion by $\omega$ and sum over a period cell. Force balance removes the velocities, and isotropy turns the rest into the volume rate:
\begin{equation}
0\le\sum\omega_{\x\y}f_{\x\y}=c\,|\mathrm{cell}|\,\tr G\le0 .
\label{eq:duality}
\end{equation}
This is the principle of virtual work: the power of the contact forces $\omega$ in a motion equals the pressure times the rate of volume change. Every opening contact contributes positive power. So if the volume does not grow, no contact opens, $\tr G=0$, and the motion is a bar flex, which is a rigid-body motion by (R). The stress alone does not suffice; see Sec.~\ref{sec:sharp}.

For a statistically homogeneous packing, Eq.~\eqref{eq:duality} holds per unit volume: the velocities drop out by force balance and the Campbell formula, up to a boundary term that is controlled by the finite mean speed; see Appendix~\ref{app:stationary}. Hence $\tr G=0$ and no contact opens, almost surely, and (R) makes $\vv_\x+G\x$ the velocity field of a rigid-body motion. A translation-invariant velocity field cannot grow linearly, so $G$ is antisymmetric and $\vv$ is constant.

\begin{theorem}[First order]
\label{thm:stationary}
A statistically homogeneous packing with properties \textup{(F)} and \textup{(R)} is translation-invariantly strictly jammed to first order.
\end{theorem}

The step to finite motions cannot use the argument that passes from first order to finite motions in a periodic cell~\cite{RothWhiteley1981,ConnellyShenSmith2014}; for infinite frameworks that implication fails in general~\cite{KastisPower2021,Power2022}. Property (K) takes the place of the periodic cell: it bounds the full relative displacements across contacts by their components along the contacts, uniformly in the system size.

\begin{theorem}[Finite motions]
\label{thm:finite}
A statistically homogeneous packing with a connected contact graph and properties \textup{(F)} and \textup{(K)} is translation-invariantly strictly jammed against finite motions.
\end{theorem}

A periodic packing with property (R) has property (K). Defects that sit in rigid patches of the packing, of finitely many kinds, raise the constant $K$ by a bounded factor; see Appendix~\ref{app:korn}. The ten-disk packing $P_{10}$ of Appendix~\ref{app:defs} has no such inequality although every periodic cell is rigid.

Importantly, the swaps of different sites can be made freely (in hcp, subject to a separation rule). The fluctuations then follow from counting, as for coin tosses: the number of spheres in a window is that of a crystal plus one independent random term per swap site.

\begin{theorem}[Number variance]
\label{thm:variance}
Let the swap sites form a lattice with cell volume $V_c$, and shift the packing by a uniform random vector. Make the swap at each site independently with probability $p\in(0,1)$. The resulting packing is statistically homogeneous and ergodic, and
\begin{equation}
\sigma_N^2(R)=(\Delta N)^2\,p(1-p)\,\frac{|B_R|}{V_c}+O(R^{d-1}).
\label{eq:variance}
\end{equation}
\end{theorem}

Hence $S(0)=(\Delta N)^2p(1-p)/(\rho V_c)>0$. More generally, if the set $Q$ of swapped sites is a statistically homogeneous point process with number density $\rho_Q$, summable pair correlations and structure factor $S_Q$, then $S(0)=(\Delta N)^2\rho_QS_Q(0)/\rho$; see Appendix~\ref{app:variance}.

\section{The hcp swap}
\label{sec:hcp}

We begin with the simplest and most intuitive swap, shown in Fig.~\ref{fig:plug}. We found it without computer assistance, in an experiment with billiard balls.

\subsection{Construction}

Let $\hcp$ be the hcp packing with close-packed layers at heights $h\Z$, $h=\sqrt{2/3}$, alternating between the stacking positions $A$ and $B$ (also called registries); its density is $\rho_0=\sqrt2$. The third stacking position, $C$, is empty in every layer. A swap site $\q$ is a $C$ position in a layer plane, where one sphere can replace three spheres of $\hcp$. These three spheres form a triangle $T_\q$ of mutually touching spheres in the same layer; they are exactly the spheres of $\hcp$ at distance $1/\sqrt3$ from $\q$. The swap at $\q$ replaces $T_\q$, the dense filling, by a single sphere at $\q$, the sparse filling.

The inserted sphere at $\q$ touches the three nearest spheres of the layer above and of the layer below, since $1/3+h^2=1$. The two triples are eclipsed, because both adjacent layers have the same stacking position; the six contact directions sum to zero and span space, so the inserted sphere is locally jammed. The nearest spheres of its own layer are at $2/\sqrt3\approx1.155$. Of the 21 neighbors of the removed spheres, three are left with ten and eighteen with eleven contacts. In fcc the site is occupied in the next layer, so this specific one-layer swap does not exist there, but a different swap does; see Sec.~\ref{sec:other}. Removing $T_\q$ without inserting a sphere leaves a compact trivacancy; arranged in tunnels, such trivacancies give the hcp crystals of Ref.~\cite{StillingerTorquato2019}, which are at least collectively jammed but not saturated.

For a set $Q$ of swap sites, making all these swaps gives the packing
\begin{equation}
\hcp_Q=\Big(\hcp\setminus\bigcup_{\q\in Q}T_\q\Big)\cup Q .
\label{eq:hq}
\end{equation}
We call $Q$ \emph{separated} if its sites are more than $2$ apart. Distances between swap sites are discrete, so this means $|\q-\q'|\ge\sqrt{14/3}\approx2.16$. Then no removed sphere of one swap touches a removed sphere of another; we call swaps with this weaker property \emph{non-touching}.

\subsection{Saturation}

Consider a swap in a layer whose two neighboring layers are intact near it. These layers have the same stacking position. A point between them at height $t\le h$ above the nearer one and at in-plane distance $\delta\le1/\sqrt3$ from its triangular lattice has squared distance at most
\begin{equation}
\delta^2+t^2\le\tfrac13+\tfrac23=1
\label{eq:sandwich}
\end{equation}
from a sphere of that layer, with equality only in the middle plane at a site of the two other stacking positions. So a further sphere could only be centered at a site of the swap's layer or at a $C$ position of that layer. A removed site is at $1/\sqrt3$ from the inserted sphere, and a $C$ position without inserted sphere has a surviving sphere at $1/\sqrt3$, because its three neighbors in the layer cannot all be removed by non-touching swaps. Away from these sites the inequality is strict. When neighboring layers carry swaps as well, the same inequality is applied inside the tetrahedra and octahedra of the hcp Delaunay tessellation (see Appendix~\ref{app:saturation}):

\begin{lemma}
\label{lem:saturation}
$\hcp_Q$ is a saturated packing for every non-touching $Q$.
\end{lemma}

Numerically, the largest hole has radius $\sqrt{0.66}\approx0.812$, against $1/\sqrt2$ in $\hcp$.

\begin{figure}[t]
\centering
\includegraphics[width=\columnwidth]{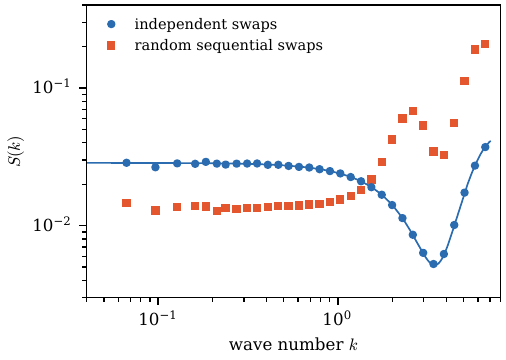}
\caption{Structure factor of two random swap arrays, averaged over directions: a finite-box illustration of Theorem~\ref{thm:variance} at the wave vectors of a periodic box of side about $120$ ($2.4\times10^6$ spheres), so that $k\ge0.05$. Circles: independent swaps on the lattice $3\av_1,3\av_2,4h\,\ez$ with $p=\tfrac12$ (Bragg peaks of this lattice omitted); the line is the exact diffuse intensity, Eq.~\eqref{eq:diffuse}. Squares: swaps placed by random sequential addition to saturation with minimal distance $\sqrt{14/3}$ in both layer types. Both tend to a positive constant as $k\to0$. For hcp, $S(k)=0$ up to the first Bragg peak at $k=4\pi/\sqrt3\approx7.26$.}
\label{fig:sk}
\end{figure}

\subsection{Stress and rigidity}

In $\hcp$ the uniform weights $\omega\equiv1$ are force balanced with mean stress $2\rho_0\Id$. Around one swap they can be corrected locally.

\begin{lemma}[Stress of a swap]
\label{lem:stress}
For a single swap there are force-balanced weights that equal $\tfrac12$ on the six contacts of the inserted sphere, lie between $\tfrac43$ and $\tfrac52$ on $45$ contacts among the $21$ neighbors of the removed spheres, and equal $1$ on all other contacts. The mean stress is unchanged.
\end{lemma}

The weights are rational (see Table~\ref{tab:stress}), and force balance is verified exactly. Since each correction only increases the weights of surviving hcp contacts, the corrections of non-touching swaps add: their sum is force balanced by linearity, is positive on every surviving contact, and satisfies $\tfrac12\le\omega\le3$ for separated $Q$. A finitely supported force-balanced correction has zero virial, so the mean stress remains $2\rho_0\Id$. This gives (F).

\begin{lemma}[Bar rigidity]
\label{lem:bar}
For separated $Q$, every bar flex of $\hcp_Q$ is a rigid-body motion.
\end{lemma}

The proof (see Appendix~\ref{app:hcp}) has two steps. The inserted sphere and the $39$ surviving spheres within distance $1.9$ form a framework that is infinitesimally rigid (exact rank $114=3\cdot40-6$), also after removing the spheres that neighboring swaps at distance $\sqrt{14/3}$ can delete from it ($20$ cases). A bar flex of $\hcp_Q$ is therefore rigid near each swap and extends to a bar flex of $\hcp$. The latter is one rigid-body motion, because the Delaunay cells of $\hcp$ are regular tetrahedra and octahedra, each rigid~\cite{Dehn1916}, which share triangular faces.

The hcp crystal has property (K) with $K=10$, certified by an exact sum of squares. The rigid patches around the swaps give it, with $K=763$, to every statistically homogeneous separated array; see Proposition~\ref{prop:korn} in Appendix~\ref{app:korn}.

\subsection{Result and sharpness}
\label{sec:sharp}

\begin{theorem}[hcp swap arrays]
\label{thm:hcp}
Let $Q$ be a separated set of swap sites. Then $\hcp_Q$ is a saturated packing with force balance \textup{(F)} and bar rigidity \textup{(R)}. No finite set of its spheres can be moved while the others are fixed. If $Q$ is periodic, $\hcp_Q$ is strictly jammed for every cell, also against finite motions. If $Q$ is statistically homogeneous, $\hcp_Q$ has quantitative rigidity \textup{(K)} and is translation-invariantly strictly jammed, to first order and against finite motions.
\end{theorem}

\begin{figure}[t]
\centering
\includegraphics[height=0.3709\columnwidth]{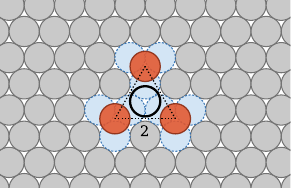}
\caption{Three swaps at mutual distance $2$ in one layer, with the inserted spheres in orange. Together they remove (pale blue) all three contacts that the sphere of the next layer (black circle) has in this layer, which frees it.}
\label{fig:sharp}
\end{figure}

Together, Theorems~\ref{thm:variance} and \ref{thm:hcp} refute the conjecture: independent swaps on any lattice of swap sites more than two apart give a counterexample. We state the simplest case in full. Let $\Lambda$ be the lattice of swap sites spanned by $3\av_1$, $3\av_2$, $4h\,\ez$, where $\av_1,\av_2$ are the in-plane lattice vectors; its cell volume is $18\sqrt2$, and neighboring sites are $3$ apart. A \emph{periodic approximant} is a packing $\hcp_{Q'}$ with a periodic set $Q'\subset\Lambda$, for instance the periodic repetition of the swaps in a finite box.

\begin{theorem}[Main result]
\label{thm:main}
Let $p\in(0,1)$, make the swap at each site of $\Lambda$ independently with probability $p$, and shift the packing by a uniform random vector. Then
\textup{(i)} the packing is saturated;
\textup{(ii)} its number variance is
\begin{equation}
\sigma_N^2(R)=\frac{2p(1-p)}{9\sqrt2}|B_R|+O(R^2),
\label{eq:main}
\end{equation}
hence $S(0)=2p(1-p)/(18-p)>0$;
\textup{(iii)} it is translation-invariantly strictly jammed, to first order and against finite motions;
\textup{(iv)} every periodic approximant is strictly jammed for every cell, also against finite motions.
\end{theorem}

Parts (i), (iii) and (iv) are Theorem~\ref{thm:hcp}, and part (ii) is Theorem~\ref{thm:variance} with $\Delta N=2$. At $p=\tfrac12$, $S(0)=1/35\approx0.029$. Theorem~\ref{thm:hcp} equally covers swaps in both layer types placed by random sequential addition with any exclusion distance above $2$; at saturation of that process about $12\%$ of the hcp spheres are removed, and numerically $S(0)\approx0.013$. In both ensembles the structure factor levels off at $S(0)$ for small wave numbers (see Fig.~\ref{fig:sk}), whereas it vanishes identically for hcp below the first Bragg peak. For a single realization, no admissible first-order motion with bounded velocities carries a macroscopic strain; see Appendix~\ref{app:stationary}. Openings with vanishing mean rate cannot be excluded for any infinite packing.

\emph{The bound is sharp as a hard-core distance:} some, not all, arrays with swaps exactly two apart fail. Take a sphere and its three contacts in the layer below. The three swap sites of that layer at horizontal distance $2/\sqrt3$ from the sphere are mutually $2$ apart, and a swap at each of them removes one of the three contacts; see Fig.~\ref{fig:sharp}. The nine remaining contacts of the sphere lie in a closed half-space, and the inserted spheres are at distance $\sqrt2$ from it. The sphere can move down: the packing is saturated but not even locally jammed.

\emph{Non-touching swaps are not enough.} Non-touching pairs exist at the distances $\sqrt{8/3}$ and $\sqrt{11/3}$. For non-touching arrays saturation and the positive stress still hold, but rigidity can fail: a periodic non-touching array with $14$ spheres per cell is saturated and carries a positive stress, yet has two periodic bar flexes, along which all contacts open at second order; see Appendix~\ref{app:hcp}. Property (R) is thus an independent requirement. The exact local rule between ``non-touching'' and ``more than two apart'' is open.

\subsection{Family of larger swaps}

\begin{figure}[t]
\centering
\includegraphics[width=\columnwidth]{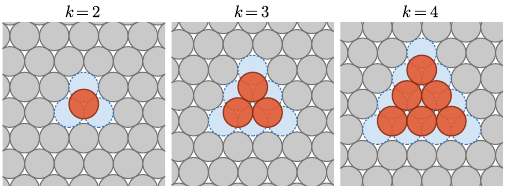}
\caption{Top view of the triangular family of swaps in one layer: removed spheres (pale blue, dashed) and inserted spheres (orange).}
\label{fig:family}
\end{figure}

The swap is the smallest member, $k=2$, of a family of larger swaps; see Fig.~\ref{fig:family}. Remove the $k(k+1)/2$ spheres of a triangular patch of side $k$ in one layer and insert $k(k-1)/2$ spheres at the $C$ positions inside it. The inserted spheres touch one another and the two adjacent layers, and $\Delta N=k$. By Eq.~\eqref{eq:sandwich} every member is saturated. For $k=3$ and $4$ a linear-programming test in periodic cells finds first-order strict jamming with a positive stress (see Appendix~\ref{app:numerics}); these are floating-point results, not proofs. Geometrically the patch is an island of the layer in the third stacking position, and its boundary carries the whole deficit. For independent swaps at fixed $p$ and fixed particle deficit per unit volume, $S(0)$ grows in proportion to $k$, as long as the swaps fit ($k$ times the deficit density small).

\section{Swaps in fcc and in the plane}
\label{sec:other}

The one-layer swap needs two aligned neighboring layers. Our general mechanism does not.

\begin{figure}[t]
\centering
\includegraphics[width=\columnwidth]{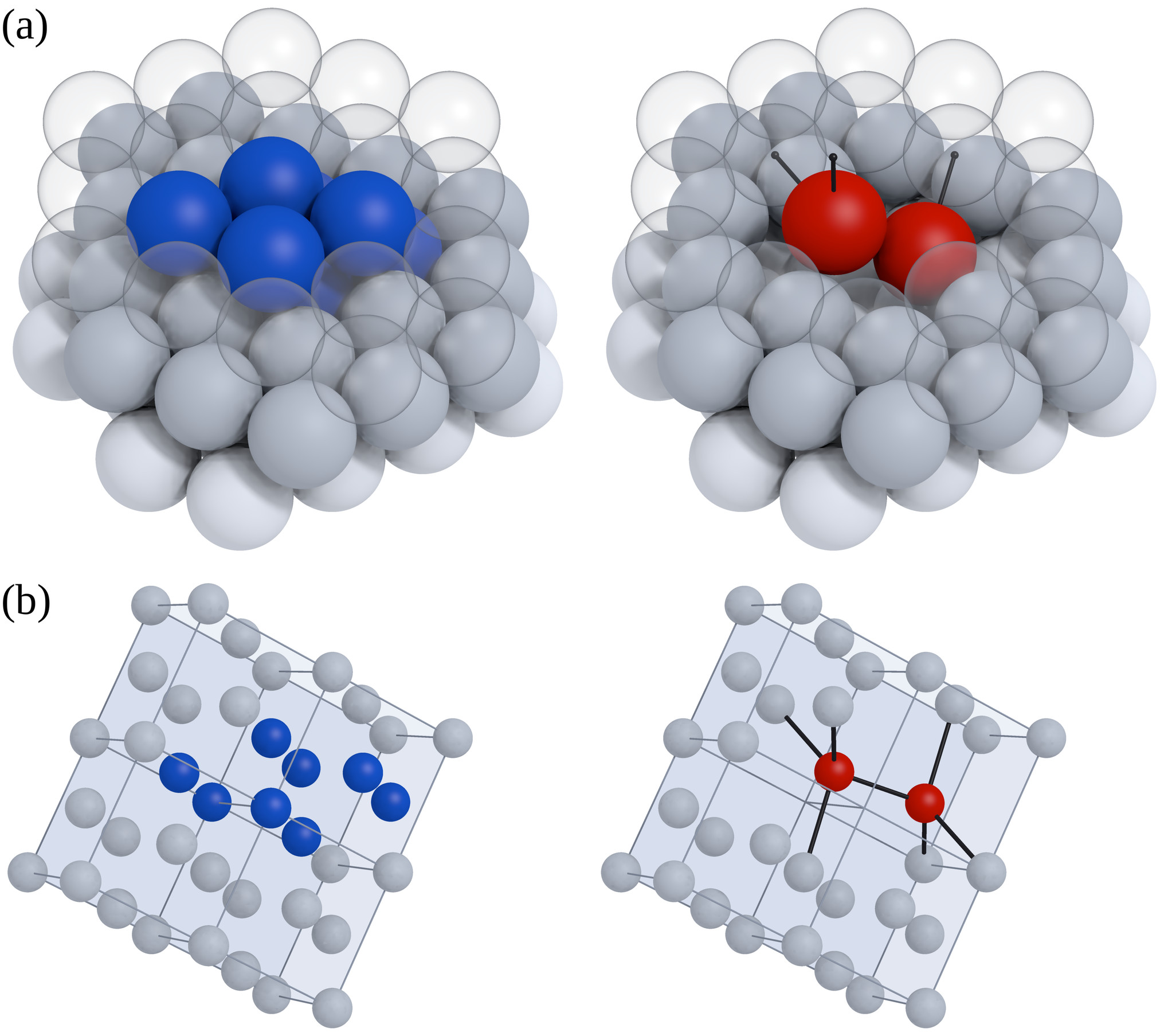}
\caption{The fcc swap, with the dense filling on the left and the sparse filling on the right. (a) Three close-packed layers as in Fig.~\ref{fig:plug}, the top one drawn as transparent shells. Left: the eight spheres that the swap removes (blue), four in the middle and four in the top layer. Right: the touching pair (red) that replaces them, between these layers. Rods mark contacts of the pair; three of the seven are visible, one of them to a sphere of the next layer, which is not drawn. (b) The same sites as small spheres in four cubic cells, seen from the same direction and at the same scale, so that every sphere lies straight below its place in (a); all eight removed spheres and all seven contacts of the pair are visible.}
\label{fig:switches}
\end{figure}

\emph{Face-centered cubic.} In fcc with unit contacts, eight spheres, distributed over two adjacent layers, are replaced by two touching spheres off the lattice sites; see Fig.~\ref{fig:switches} and, for the coordinates, Appendix~\ref{app:other}. Each sphere of this pair also touches three unchanged spheres. The two inserted spheres overlap exactly the eight removed sites, so the swaps on a lattice of swap sites with cell volume $48\sqrt2$ ($96$ or $90$ spheres per cell) can be made independently. Every assignment is saturated, with squared hole radius at most $41/50$. The fcc weights are corrected locally around each swapped site, with weights between $157/193$ and $8147/2702$ over all assignments and unchanged mean stress, which gives (F). The backbone is covered by a face-connected family of regular tetrahedra and octahedra whose periodic images remain connected in the infinite packing, and the spheres of both fillings are fixed by three or more independent contacts; this gives (R). Here $\Delta N=6$ and $S(0)=18p(1-p)/(48-3p)$, about $0.097$ at $p=\tfrac12$.

\begin{figure}[t]
\centering
\includegraphics[width=\columnwidth]{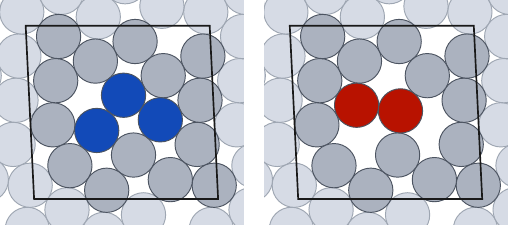}
\caption{The planar swap in the colors of Fig.~\ref{fig:plug}. A backbone of $14$ disks per cell (gray) leaves a cavity that holds either three disks (left, dense filling, blue) or two (right, sparse filling, red). The parallelogram is one cell; backbone disks of the neighboring cells are drawn in pale gray. The filling of every cell can be chosen independently.}
\label{fig:planar}
\end{figure}

\emph{Disks in the plane.} A periodic backbone of $14$ disks per cell admits a dense filling of three disks and a sparse filling of two (see Fig.~\ref{fig:planar}), independently in every cell of area $\mathcal A=(7\sqrt{11}+43\sqrt3)/6\approx16.28$. Every assignment is a saturated packing (squared hole radius at most $(7+\sqrt{33})/18\approx0.71$) with a positive, force-balanced, isotropic stress; see Lemma~\ref{plx:lem:exact}. The bare backbone has a single strain mode, which either filling blocks, and rigid frames of three cells give (R) for every assignment; see Corollary~\ref{plx:cor:bar}. With $\Delta N=1$, $S(0)=p(1-p)/(17-p)$, about $0.015$ at $p=\tfrac12$. The packing fractions are $0.820$ and $0.772$ and the mean contact numbers $4.82$ and $4.50$, not far above the isostatic value $4$: on $m$ cells the host has $7m-1$ redundant contacts, and each swap uses three of them; see Appendix~\ref{app:budget}.

\emph{Random placement and families.} The fcc swap has $12$ orientations. For swaps at arbitrary positions and in arbitrary orientations whose centers are more than $\sqrt{45}/2\approx3.354$ apart (\emph{separated} fcc swaps), all conclusions of Theorem~\ref{thm:hcp} hold; see Theorem~\ref{fccx:thm} in Appendix~\ref{app:fccx}. Unlike for the hcp swap, the stress correction of one swap lowers some lattice weights, so (F) needs a bound for the worst case over all overlaps; it is certified in exact arithmetic. Some exclusion is necessary: three swaps at mutual distance $\sqrt{31}/2\approx2.784$ free a lattice sphere. Whether distance $2\sqrt2$ suffices is open; numerically no array failed. On a fixed lattice the swap sites can be much denser: every assignment is certified on a lattice with $24$ fcc sites per swap site, against $96$ above. Overlapping swaps merge into larger defects, in chain and sheet families that are the analogs of the triangular family. For the planar swap every assignment is admissible, bar rigidity holds for arbitrary flexes (see Corollary~\ref{plx:cor:bar}), and enlarged cavities gave no further filling numbers; see Appendix~\ref{app:plx}.

\emph{Translation-invariant strict jamming.} For the fcc and planar swaps, (R) holds for every assignment and for arbitrary, not only periodic, bar flexes, so Theorem~\ref{thm:stationary} applies directly. The fcc crystal has property (K) with $K=8$, which is sharp, and the rigid patches that prove (R) also give (K) for the swap arrays; see Proposition~\ref{prop:kornswitch}. By Theorems~\ref{thm:stationary} and \ref{thm:finite}, statistically homogeneous separated arrays of fcc swaps and independent random fillings of the fcc swap lattices and of the planar swap sites are therefore translation-invariantly strictly jammed, to first order and against finite motions.

\emph{Status.} All certificates used in this section are exact and will be made available upon publication (see Data availability): saturation, (F) and (R) for every assignment of the fcc swap on the lattice above and of the planar swap; see Appendices~\ref{app:fccx} and \ref{app:plx}. The planar stress has weights between $0.0138$ and $2.61$ times the mean weight of the all-sparse packing. Table~\ref{tab:status} lists the status of all three constructions.

\begin{table}[t]
\caption{Status of the results. ``Exact'' entries are computer-assisted in exact arithmetic; ``proved'' entries are proved in the text: (S) for hcp is Lemma~\ref{lem:saturation}, (K) in fcc and in the plane follows from Proposition~\ref{prop:kornswitch}, and the last three rows follow from the rows above them. The rows for (K) and for translation-invariant strict jamming refer to statistically homogeneous arrays. The hcp column refers to separated swap arrays, the fcc column to the swap lattices and to arrays with center distance above $\sqrt{45}/2$.}
\label{tab:status}
\begin{ruledtabular}
\begin{tabular}{lccc}
 & hcp & fcc & plane \\
\hline
Saturation (S) & proved & exact & exact \\
Force balance (F) & exact & exact & exact \\
Bar rigidity (R) & exact & exact & exact \\
Quantitative rigidity (K) & exact & proved & proved \\
Periodic arrays\footnotemark[1] & proved & proved & proved \\
First order\footnotemark[2] & proved & proved & proved \\
Finite motions\footnotemark[2] & proved & proved & proved \\
\end{tabular}
\end{ruledtabular}
\footnotetext[1]{Strictly jammed for every cell, also against finite motions.}
\footnotetext[2]{Translation-invariantly strictly jammed; see Definition~\ref{def:stationary}.}
\end{table}

\section{Conclusions}
\label{sec:consequences}

Independent random swaps on a lattice of swap sites give saturated infinite packings of identical spheres that are not hyperuniform. They are strictly jammed in each of three senses: (i) translation-invariant strict jamming to first order [see Definition~\ref{def:stationary}(a)]; (ii) strict jamming against translation-invariant finite motions that are uniformly continuous in time, with the same modulus for all spheres, for instance with bounded speeds [see Definition~\ref{def:stationary}(b)]; (iii) they are local limits of periodic packings with ever larger cells, each strictly jammed for every cell, also against finite motions [see Theorem~\ref{thm:main}(iv) and Table~\ref{tab:status}]. We have thus refuted the conjecture of Torquato and Stillinger~\cite{TorquatoStillinger2003} in each of these senses. In (iii) the infinite-system limit comes before the large-window limit: every periodic packing is hyperuniform, however large its cell.

The examples are consistent with the refinement of Ref.~\cite{Torquato2021}: each is a crystal with defects. They show that the defects it anticipated exist already among point-like defects, and they shift the weight of the conjecture onto the term ``defect-free''. To retain its content for disordered packings, this term should also apply to idealized disordered jammed states such as MRJ packings.

Since $S(0)$ is proportional to a free defect density, counterexamples exist with $S(0)$ below any numerical resolution. The magnitude of a measured $S(0)$ can therefore not decide the 2003 statement; the question is which structural property forces $S(0)$ to vanish. None of this contradicts the evidence that carefully prepared MRJ packings are hyperuniform~\cite{Donev2005,ZacharyJiaoTorquato2011PRL,KlattTorquato2016,Atkinson2016,Maher2023,AtkinsonStillingerTorquato2014}. All our hosts are overconstrained, the planar one only slightly, and for our defects this is necessary: a swap uses up $21$, $54$ and $3$ redundant contacts, respectively, so that a density $\rho_Q$ of defects requires a host, of density $\rho_H$, with mean contact number $\bar Z\ge2d+2\beta\rho_Q/\rho_H$, where $\beta$ is this number; see Appendix~\ref{app:budget}. Counting does not exclude swaps that remove exactly $d$ contacts per sphere, but for identical spheres in the bulk we know of none.

The fluctuations are paid for with redundant contacts. For independent swaps on our lattices,
\begin{equation}
S(0)<\frac{(\Delta N)^2}{2\beta}\,(\bar Z-2d),
\end{equation}
with prefactors $2/21$, $1/3$ and $1/6$ for the hcp, fcc and planar swaps; see Appendix~\ref{app:hosts}. Counting sets no threshold: the mean contact number $\bar Z$ of our packings ranges from $12$ down to $8$ in space and from $4.82$ to $4.5$ in the plane. Crystalline order is needed only locally: the hcp swap can be made in any saturated packing with properties (F) and (R) that contains a cluster of $36$ spheres from three close-packed layers, provided that the contact forces in the cluster differ by less than a factor $7/5$; see Theorem~\ref{host:thm:cluster}. The cluster holds $30$ redundant contacts, of which the swap uses $21$; isostatic packings contain no such cluster. All our packings have Bragg peaks. Whether swaps occur in strictly jammed saturated packings without Bragg peaks is open.

Further open points are the exact local rule for admissible swap configurations and the maximal swap density in hcp, the smallest admissible distance between fcc swaps and a proof for their families at all sizes, and a three-dimensional packing that is strictly jammed for every cell but not translation-invariantly strictly jammed.

We have examined a long-standing conjecture, already refined once~\cite{Torquato2021}, to understand how two global properties of packings, hyperuniformity and strict jamming, are related. To this end we compared notions of jamming for infinite packings and showed that even the strictest of them admits defects in overconstrained crystals that change the number of spheres. For defects of this kind, overconstraint is necessary. At each defect, the same cage of surrounding spheres jams either of two fillings with different particle numbers. Placed at random, such defects destroy hyperuniformity like vacancies~\cite{KimTorquato2018}, but they leave no hole. They may therefore help to understand the role of defects in rigid packings and of cages in glasses~\cite{WeeksWeitz2002}. An array of swap sites is a random alloy of its two fillings, and $S(0)$ is the long-wavelength limit of its Laue diffuse scattering~\cite{BaakeBirknerMoody2010,FlimmelLotz2026}. In a substitutional alloy the two species differ in scattering strength; here they differ in particle number, so that the fluctuations appear in the density itself. These packings are out of thermal equilibrium. A strictly jammed packing cannot be compressed, so that the compressibility relation $S(0)=\rho k_BT\kappa_T$ of equilibrium would give $S(0)=0$~\cite{Torquato2018,Hopkins2012}; the positive $S(0)$ of our packings stems from defects whose density is fixed by the preparation, not by thermodynamics.

\begin{figure*}[t]
\centering
\includegraphics[width=0.92\textwidth]{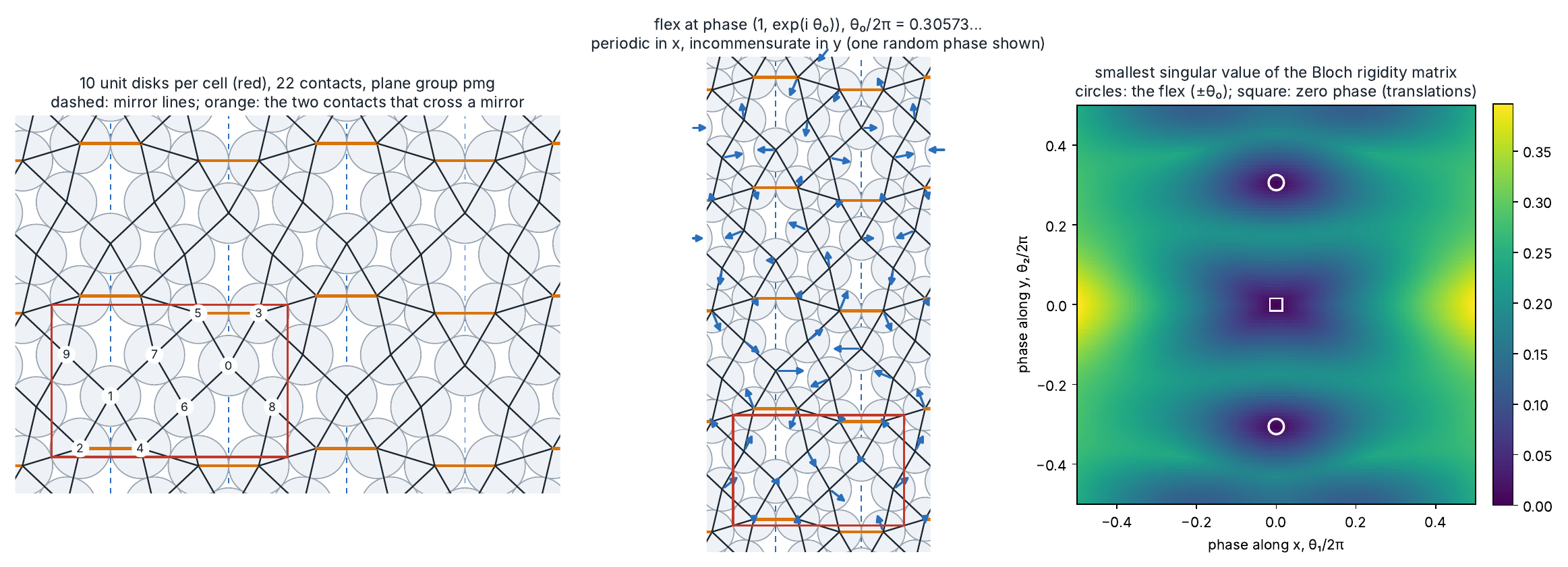}
\caption{The packing $P_{10}$: strictly jammed for every cell, but not translation-invariantly strictly jammed. Left: contact graph, cell (red), mirror lines (dashed). Center: the flex at the incommensurate phase. Right: smallest singular value of the Bloch rigidity matrix over the Brillouin zone; it vanishes at zero phase (translations) and at the two phases $(1,e^{\pm i\theta_0})$.}
\label{fig:p10}
\end{figure*}

\begin{acknowledgments}
M.A.K. acknowledges support by the Initiative and Networking Fund of the Helmholtz Association under the call Helmholtz Young Investigator Groups (VH-NG-19-34, DataMat) and by the Deutsche Forschungsgemeinschaft (DFG, German Research Foundation) through the SPP 2265, under grant number KL 3391/2-2. S.T. acknowledges funding and support of the U.S. Army Research Office under Cooperative Agreement No.~W911NF-22-2-0103.
\end{acknowledgments}

\section*{Use of AI tools}
Starting from our original findings, ideas and notes, including the billiard-ball experiment in which the hcp swap was found, we used large language models to develop definitions and proofs, to compute the exact certificates and the numerical checks, to run the simulations, to create the figures (from POV-Ray and matplotlib scripts written by the models), and to draft and review the text. The authors revised the manuscript in several iterations, checked the main arguments and all references by hand, and take full responsibility for the content of this paper; the computer-assisted parts rest on exact certificates.

\section*{Data availability}

The exact certificates and the programs that verify them will be made available upon publication.

\appendix

\section{Strict jamming of infinite packings}
\label{app:defs}

Torquato and Stillinger define the jamming categories for particles in a container with impenetrable, possibly deformable walls and stress that the classification depends on the boundary conditions~\cite{TorquatoStillinger2001}. Donev \emph{et al.} restate them for periodic packings, where the boundary is the lattice, and test the first-order version by linear programming~\cite{DonevJAP2004,DonevJCP2004}; they note that the result depends on the choice of cell and that infinite packings are delicate. Connelly, Shen and Smith~\cite{ConnellyShenSmith2014} call a periodic packing consistently strictly jammed if it is strictly jammed for every period lattice, and prove for one lattice that strict jamming is equivalent to strict infinitesimal rigidity of the strut framework (their Theorem~4.2) and to bar rigidity with strain plus a stress with isotropic stress tensor (Theorem~4.3); consistent strict jamming is equivalent to strict jamming on one lattice plus consistent periodic jamming (Corollary~5.1). For bar frameworks the first-order counterparts are periodic rigidity for one lattice, ultrarigidity, i.e., rigidity for every lattice~\cite{ConnellyShenSmith2014}, and periodic rigidity with a rigid unit mode spectrum~\cite{OwenPower2011,Power2014} that is a single point.

\emph{Bounded displacements are not enough.} Let $X$ be any packing with two centers in a ball $B_R$, and $\Pi_R$ the nearest-point projection onto $B_R$. The motion $\x\mapsto\x+t\,\Pi_R(\x)$, $t\in[0,1]$, moves no sphere by more than $R$, is not rigid, and decreases no distance, because projections onto convex sets satisfy $(\Pi\x-\Pi\y)\cdot(\x-\y)\ge|\Pi\x-\Pi\y|^2$. The translation of a half-space is another example. The half-space translation opens contacts of zero density. The projection opens almost every contact outside the ball, at rates that decay like $R/|\x|$, so its mean opening rate per unit volume vanishes. Neither exists in a periodic cell. Allowing instead an affine deformation plus displacements of finitely many spheres is too weak for the strict part: it tests the contact directions of a single undisturbed sphere only.

\emph{Proof of Proposition~\ref{prop:implies}.} Let $P$ be periodic, $\Gamma'$ a lattice of periods, $(\vv,G)$ a $\Gamma'$-periodic admissible first-order motion, and $U'$ uniform on a cell of $\Gamma'$. Then $P+U'$ has the law of the randomly shifted packing, and $P+U'$ and $(\vv(\cdot-U'),G)$ are jointly invariant in law under translations, with bounded velocities; hence the motion is trivial. \qed

\emph{The converse fails in the plane.} Figure~\ref{fig:p10} shows a periodic packing $P_{10}$ of unit disks with ten disks and $22$ contacts per rectangular cell $a\times b$, $a=2+\sqrt{33}/3$, $b=(\sqrt3+\sqrt{11})/2$ (plane group $pmg$, density $0.7947$); Table~\ref{tab:p10} lists the centers. It was found by a symmetry-constrained search.
(i) $P_{10}$ is strictly jammed on its primitive cell: the rigidity matrix with strain has rank $21$, and there is a positive force-balanced stress with isotropic stress tensor.
(ii) The Bloch rigidity matrix $R(z,w)$ has full column rank $20$ for all phases $|z|=|w|=1$ except $(1,1)$ and $(1,e^{\pm i\theta_0})$, with $\cos\theta_0=(3-\sqrt{33})/8$.
(iii) $2\cos\theta_0$ is a root of $2x^2-3x-3$ and thus no algebraic integer, so $e^{i\theta_0}$ is not a root of unity.
By (i)--(iii), no flex exists on any finite cover, whose phases are roots of unity, and $P_{10}$ is strictly jammed for every cell (Corollary~5.1 of Ref.~\cite{ConnellyShenSmith2014}), also against finite motions (Theorem~4.2 there). But with $\uu$ in the kernel of $R(1,e^{i\theta_0})$ and a uniform random phase $\phi$, the velocities $\vv=\operatorname{Re}\big(e^{i(\phi+n_2\theta_0)}\uu_i\big)$ of disk $i$ in cell $(n_1,n_2)$ form a bounded, nonconstant translation-invariant motion with $G=0$ and vanishing opening rates. Hence $P_{10}$ is not translation-invariantly strictly jammed to first order. $P_{10}$ is periodic and hence hyperuniform; it separates the definitions and is not a counterexample. Because the rates vanish exactly, $\x+t\vv_\x$ is even a finite nonoverlapping motion for small $t$. Statements (i)--(iii) are certified in exact arithmetic over $\mathbb{Q}(\sqrt{33})$ and were confirmed by an independent re-implementation. The collective analog, a packing whose bar framework is rigid on every finite cover but not at all phases, is contained in a remark of Sec.~9.2 of Ref.~\cite{ConnellyShenSmith2014}; that packing is not strictly jammed. A three-dimensional example with equal spheres is not known to us.

\begin{table}[b]
\caption{Disk centers $(x,\,y/\sqrt3)$ of $P_{10}$ in the cell $a\times b$, with $r=\sqrt{33}$.}
\label{tab:p10}
\begin{ruledtabular}
\begin{tabular}{cccc}
$x$ & $y/\sqrt3$ & $x$ & $y/\sqrt3$\\
\hline
$\tfrac14$ & $\tfrac12+\tfrac r{12}$ & $\tfrac54+\tfrac r6$ & $\tfrac r{12}$ \\[2pt]
$\tfrac r{12}$ & $\tfrac1{12}$ & $1+\tfrac r4$ & $\tfrac5{12}+\tfrac r6$ \\[2pt]
$\tfrac12+\tfrac r{12}$ & $\tfrac7{12}$ & $\tfrac32+\tfrac r4$ & $\tfrac r6-\tfrac1{12}$ \\[2pt]
$1+\tfrac r{12}$ & $\tfrac1{12}$ & $2+\tfrac r4$ & $\tfrac5{12}+\tfrac r6$ \\[2pt]
$\tfrac34+\tfrac r6$ & $\tfrac12+\tfrac r{12}$ & $\tfrac74+\tfrac r3$ & $\tfrac r{12}$ \\
\end{tabular}
\end{ruledtabular}
\end{table}

\section{Hard walls and periodic cells}
\label{app:walls}

Torquato and Stillinger classified nine lattice packings in commensurate hard-wall containers (Table~1 of Ref.~\cite{TorquatoStillinger2001}) and noted that periodic boundary conditions are substantially less confining, with the simple cubic packing as the example. When all periodic cells are tested, only the triangular, fcc, and hcp packings of their list remain collectively jammed (Table~I of Ref.~\cite{DonevJAP2004}). Fixed spheres as an effective container are used in Ref.~\cite{DonevJCP2004}.

\emph{One cell and every cell.} Table~I of Ref.~\cite{DonevJAP2004} lists the smallest cells with an unjamming motion. Its lattices are examples for collective jamming only. The square, simple cubic, and bcc packings are collectively jammed in the primitive cell and unjam in a cell of two spheres, the honeycomb and diamond packings in a cell of four. But in each primitive cell a deformation of the cell already violates strict jamming, because a strictly jammed cell with $N$ spheres needs at least $dN+d(d-1)/2$ contacts. Packings that are strictly jammed in one cell and not for every cell are given in Sec.~5 of Ref.~\cite{ConnellyShenSmith2014}: one of two disk sizes, of the type of Fig.~\ref{fig:notions}(c), and for equal spheres a network of octahedra with three spheres per cell. For equal disks the question is left open there. An explicit network of this kind is the fcc packing without one of its four simple cubic sublattices: regular octahedra that share corners, with three spheres and twelve contacts per cubic cell and packing fraction $\pi/(4\sqrt2)\approx0.555$. In the primitive cell the $12\times12$ rigidity matrix with strain is invertible, and unit weights are a force-balanced stress with isotropic stress tensor, so the packing is strictly jammed. In the cell of $2\times2\times1$ periods the octahedra can rotate about the third axis, with alternating sense along the two other axes. All contact rates vanish, and the packing is not collectively jammed. Successive layers of octahedra rotate independently, so the floppy modes fill the line $(\tfrac12,\tfrac12,\xi)$ of wave vectors. These statements are certified in exact arithmetic; the exact certificates will be made available upon publication (see Data availability).

\emph{Flat walls are mirrors.} Let $N$ spheres lie in the box $K=\prod_i[0,L_i]$ with hard walls, that is, with centers in $\prod_i[\tfrac12,L_i-\tfrac12]$. A sphere touches a wall if its center is at distance $\tfrac12$ from it. Let the box deform into $\prod_i[0,(1+tG_{ii})L_i]$ with a diagonal matrix $G$, and let the spheres have the velocities $G\x+\vv_\x$. The gap between a sphere at $\x$ and a wall with outward normal $\mathbf n=\pm\mathbf e_i$ that it touches opens at the rate
\begin{equation}
g_\x=-\vv_\x\cdot\mathbf n+\tfrac12G_{ii}.
\label{eq:wallrate}
\end{equation}
Reflections in all walls turn the packing into a periodic packing $\tilde X$ with cell $\prod_i[0,2L_i]$. A sphere keeps its distance from a wall exactly if it does not overlap its mirror image, so the motions of the packing in the box, at fixed walls or with walls that stay flat and perpendicular, are exactly the mirror-symmetric motions of $\tilde X$, whose cell then stays rectangular. To first order, extend $\vv$ to $\tilde X$ by the same reflections. Then every contact of $\tilde X$ has the rate~\eqref{eq:rates} of the contact of which it is an image, a sphere and its mirror image separate at the rate $2g_\x$, and the admissible motions correspond. If $\tilde X$ is collectively (strictly) jammed in its cell, the packing is therefore collectively jammed in the box (also against volume-nonincreasing deformations that keep the box rectangular). The converse fails: the $n^d$ spheres of the simple cubic packing in the box $[0,n]^d$ are jammed, because every row is clamped between two walls, while in the periodic packing $\tilde X$ the rows slide. A shear that tilts the walls is not mirror symmetric and has no periodic counterpart.

\emph{Walls of spheres.} A piece of an infinite packing $X$ fits no flat-walled box in general, but the surrounding spheres can serve as walls~\cite{DonevJCP2004}. Call a finite set $S\subset X$ a \emph{container}; the spheres of $X\setminus S$ are its walls. A first-order motion of the container consists of velocities $\vv_\x$ that vanish outside $S$ and a velocity gradient $G$ that carries the walls along. It is admissible if $\tr G\le0$ and the rates~\eqref{eq:rates} are nonnegative on all contacts with at least one end in $S$; contacts between two wall spheres are not tested. $X$ is \emph{collectively jammed in $S$} if every admissible motion with $G=0$ vanishes, and \emph{strictly jammed in $S$} if every admissible motion has $\vv=0$ and antisymmetric $G$. For $G=0$ this is jamming against finite motions as well: $\x+t\vv_\x$ has no overlaps for small $t$, and conversely first-order jamming excludes finite motions~\cite{RothWhiteley1981,Connelly2008}. Collective jamming in every container is finite stability in the sense of Ref.~\cite{BezdekBezdekConnelly1998}.

\begin{proposition}
\label{prop:walls}
\textup{(a)} A periodic packing that is collectively jammed for every cell is collectively jammed in every container.
\textup{(b)} A statistically homogeneous packing that is translation-invariantly strictly jammed to first order is almost surely collectively jammed in every container.
\textup{(c)} For a periodic packing that is strictly jammed for every cell there is an $\varepsilon>0$ such that it is strictly jammed in every container that consists of $m$ period cells and has fewer than $\varepsilon m$ contacts with its walls.
\end{proposition}

\emph{Proof.} (a) Let $\vv\neq0$ be admissible for the container $S$ with $G=0$, and let $\Lambda'$ be a lattice of periods whose nonzero vectors are longer than the diameter of $S$ plus $2$, chosen such that some sphere lies outside the translates of $S$ by $\Lambda'$ (pass to $2\Lambda'$ if necessary). No contact touches two of these translates, so the $\Lambda'$-periodic repetition of $\vv$ is admissible. It vanishes outside the translates and is not constant, so the packing is not collectively jammed for the cell of $\Lambda'$.

(b) Suppose that with positive probability some container is not collectively jammed. Then for some $R$ the spheres $\x$ for which $X\cap B_R(\x)$ carries a nonzero admissible motion with $G=0$ form a point process of positive number density. With independent random marks, thin it to a subset with mutual distances above $2R+2$, and choose for each of its points such a motion, with speeds at most $1$, by a rule that commutes with translations (for instance the normalized projection of independent Gaussian marks onto the cone of admissible motions, where it is nonzero). No contact touches two of the balls, so the sum of the chosen motions is admissible. It is bounded and translation invariant with $G=0$. After multiplication of its terms by independent random amplitudes, uniform in $[1,2]$, it is still admissible and bounded, and with positive probability it is not constant. This contradicts translation-invariant strict jamming to first order.

(c) Fix a period lattice. By Theorem~4.3 of Ref.~\cite{ConnellyShenSmith2014} the packing has no periodic bar flex with a nonzero symmetric strain, and a periodic force-balanced stress $\omega_0>0$ whose stress tensor per cell, $\sigma(\omega)=\sum\omega_{\x\y}(\y-\x)\otimes(\y-\x)$ summed over the contacts of a cell, is $c\,\Id$ with $c>0$. The first property means that $\sigma$ maps the periodic force-balanced weights onto all symmetric matrices. Hence there are $\delta>0$ and $\omega_{\max}$ such that every symmetric $\Psi$ with $|\Psi|\le\delta$ is matched by periodic force-balanced weights $0<\omega\le\omega_{\max}$ with $\sigma(\omega)=c\,\Id+\Psi$. Let $(\vv,G)$ be admissible for a container of $m$ cells with $b$ wall contacts, with $G$ symmetric. Multiply the rates by $\omega$ and sum over the contacts with an end in $S$. The velocities drop out by force balance in $S$, and
\begin{align*}
0\le\sum\omega f={}&m\,\tr\!\big(G(c\,\Id+\Psi)\big)\\
&+\tfrac12\sum\nolimits'\omega\,(\y-\x)\cdot G(\y-\x),
\end{align*}
where the last sum runs over the wall contacts. With $\Psi=-\delta G/|G|$ and $\tr G\le0$ this gives $0\le\big(\tfrac12\omega_{\max}b-\delta m\big)|G|$, so $G=0$ if $b<\varepsilon m$ with $\varepsilon=2\delta/\omega_{\max}$. Then $\vv=0$ by part (a). \qed

Part (c) needs large containers with few wall contacts: a single sphere with few contacts can come loose when its cage deforms, and so can a thin strip of spheres of any length. If the contacts between wall spheres are tested as well, the test becomes weaker; this is the affine deformation plus finitely many displaced spheres of Appendix~\ref{app:defs}.

\emph{No converse.} The examples are packings whose contacts lie on full straight lines of touching spheres. On such a line unit weights are force balanced. In a container the rates along a line, summed from wall to wall over $k$ contacts of direction $\mathbf n$, give $k\,\mathbf n\cdot G\mathbf n$, because the velocities telescope. (i) In $\Z^d$ with $G=0$ all rates therefore vanish, and every sphere is clamped along $d$ lines: $\Z^d$ is collectively jammed in every container~\cite{BezdekBezdekConnelly1998}. It is not collectively jammed in the periodic cell of two spheres, where the rows slide, and a shear of the walls along the rows unjams every container. (ii) In the kagome packing every disk lies on two of three line directions. For a container with two touching disks all three occur, so $\mathbf n\cdot G\mathbf n\ge0$ for each of them; their sum is $\tfrac32\tr G\le0$, hence $G$ is antisymmetric, all rates vanish, and every disk is clamped along two lines. The kagome packing is strictly jammed in every such container, in line with the footnote to Table~1 of Ref.~\cite{TorquatoStillinger2001}, but in no periodic cell is it even collectively jammed; see Fig.~\ref{fig:notions}(b). (iii) In the octahedral network above every sphere lies on four of the six fcc line directions, and the same argument applies: it is strictly jammed in every container with two touching spheres and in its primitive periodic cell, but not for every cell. In the other direction, one cell does not control the containers: the honeycomb packing is collectively jammed in its primitive cell, but a hexagon of six disks can rotate between fixed neighbors.

\emph{Numerical tests.} For the nine lattices of Table~1 of Ref.~\cite{TorquatoStillinger2001}, first-order tests in containers of up to $178$ spheres reproduce the hard-wall classification given there (for the kagome packing that of its footnote), and tests in periodic cells reproduce Table~I of Ref.~\cite{DonevJAP2004}. Separated swap arrays are collectively jammed in every container; see Theorem~\ref{thm:hcp}. The argument of part (c), with the stresses of Appendix~\ref{app:stationary}, makes them strictly jammed in every sufficiently large ball; in random arrays all $90$ tested containers of $4$ to $357$ spheres were strictly jammed. The packing $P_{10}$ of Appendix~\ref{app:defs} is strictly jammed for every cell and, by Proposition~\ref{prop:walls}(c), in every container of sufficiently many period cells with few wall contacts per cell (numerically, in all tested disk-shaped containers of $13$ to $544$ disks), and still has its floppy mode: neither periodic cells nor containers detect an incommensurate wave vector. Thin containers are not covered: the disks of $P_{10}$ with $r/12\le y/\sqrt3\le r/6-1/12$ in Table~\ref{tab:p10}, four per cell in a band of width $0.7$, form containers of any length along $x$ that are collectively but not strictly jammed.

\section{Saturation}
\label{app:saturation}

\emph{Proof of Lemma~\ref{lem:saturation}.} $\hcp_Q$ is a packing: an inserted sphere is at distance at least $1$ from all surviving spheres, and the inserted spheres of non-touching swaps are at least $\sqrt{8/3}$ apart. Let $\x$ be at distance at least $1$ from all centers of $\hcp_Q$. If $\x$ is a site of $\hcp$, it is removed and the sphere inserted in its place is at $1/\sqrt3$. Otherwise $\x$ lies in a Delaunay cell of $\hcp$, a regular tetrahedron or octahedron of edge $1$, and all vertices of the cell closer than $1$ to $\x$ are removed.

\emph{Tetrahedron.} Every point other than a vertex is closer than $1$ to all four vertices. The four vertices touch one another, so they would be removed by the same swap, which removes only three spheres.

\emph{Octahedron.} The octahedra are centered on the $C$ columns; the bottom face is the triangle $T_\q$ of the swap site $\q$ below the center and the top face is $T_{\q'}$, $\q'=\q+h\,\ez$. Suppose first that neither $\q$ nor $\q'$ is in $Q$. A swap in the layer of $\q$ removes at most one vertex of the bottom face, and two such swaps would have touching removed spheres. So at most one bottom and one top vertex are removed, and these do not touch: they are opposite. The four other vertices form a square around the axis through the removed pair. With the octahedron as $\{|x_1|+|x_2|+|x_3|\le1/\sqrt2\}$ and this axis along $x_1$, distance at least $1$ from the four vertices means $|\x|^2-\sqrt2|x_j|\ge\tfrac12$ for $j=2,3$, while $|\x|^2\le\tfrac12$ in the octahedron with equality only at vertices. So $\x$ is a vertex, a case already excluded. Suppose now $\q\in Q$. Then the top vertices survive, since each touches two spheres of $T_\q$. Measured from $\q$, the point $\x$ has height $t\le h$ and in-plane distance $\delta\le1/\sqrt3$, so $|\x-\q|^2=\delta^2+t^2\le1$ as in Eq.~\eqref{eq:sandwich}, with equality only at the top vertices, which are occupied. The case $\q'\in Q$ is the mirror image. \qed

The proof gives no bound on the hole size. Voronoi computations in periodic cells give the largest hole radius $\sqrt{0.66}$ for a single swap, for dense random separated arrays, for the non-touching array of Appendix~\ref{app:hcp} and for the triangular family with $k=2,\dots,7$.

\emph{One modified layer.} If one layer is modified between two intact layers of equal stacking position, Eq.~\eqref{eq:sandwich} shows that the admissible fillings of the middle plane are the sets of sites of the two other stacking positions without two sites at distance $1/\sqrt3$, and that the packing is saturated exactly when no further site can be added. Perfect hcp, the swap, and the triangular family are examples; in the family every removed site is next to an inserted one, and every empty $C$ position keeps a surviving neighbor.

\section{Certificates for the hcp swap}
\label{app:hcp}

All exact computations use integer coordinates $(a,b,c)$ with $\x=(a/2,\,b\sqrt3/6,\,ch)$, in which squared distances are rational and force balance splits into three rational equations.

\begin{table}[t]
\caption{Stress of Lemma~\ref{lem:stress} for a swap at $\q$. Spheres are labeled by their distance from $\q$ and by their layer ($0$: layer of the swap, $\pm1$: adjacent layers). All other contacts have weight $1$. The weights have the $D_{3h}$ symmetry of the swap.}
\label{tab:stress}
\begin{ruledtabular}
\begin{tabular}{llcc}
sphere 1 & sphere 2 & contacts & weight \\
\hline
inserted & $1$, layer $\pm1$ & 6 & $1/2$ \\
$1$, layer $\pm1$ & $1$, same layer & 6 & $5/3$ \\
$1$, layer $\pm1$ & $\sqrt2$, same layer & 12 & $3/2$ \\
$1$, layer $\pm1$ & $2/\sqrt3$, layer $0$ & 6 & $5/2$ \\
$\sqrt2$, layer $\pm1$ & $\sqrt{7/3}$, layer $0$ & 12 & $3/2$ \\
$2/\sqrt3$, layer $0$ & $\sqrt{7/3}$, layer $0$ & 6 & $5/3$ \\
$\sqrt{7/3}$, layer $0$ & $\sqrt{7/3}$, layer $0$ & 3 & $4/3$ \\
\end{tabular}
\end{ruledtabular}
\end{table}

\emph{Stress.} Table~\ref{tab:stress} lists the weights of Lemma~\ref{lem:stress}. They were found by a linear program that maximizes the smallest weight (the optimum $\tfrac12$ is attained on the contacts of the inserted sphere) and verified exactly. The correction $\chi_\q$ to the uniform hcp weights is supported on the contacts among the inserted sphere, the removed spheres and their $21$ neighbors; it equals $-1$ on the contacts of removed spheres, $\tfrac12$ on the contacts of the inserted sphere and is at least $\tfrac13$ elsewhere on its support. For non-touching $Q$, the contacts of the removed spheres of one swap are not in the support of another correction, so $\omega=1+\sum_\q\chi_\q$ vanishes exactly on the removed contacts and is a force-balanced stress of $\hcp_Q$ with $\omega\ge\tfrac12$. For separated $Q$ at most two corrections overlap on a contact and $\omega\le3$. \emph{Virial.} For a finitely supported force-balanced $\chi$, $\sum\chi_{\x\y}(\y-\x)\otimes(\y-\x)=-\sum_\x\x\otimes\sum_{\y\sim\x}\chi_{\x\y}(\y-\x)=0$. Every hcp sphere has $\sum_{\y\sim\x}(\y-\x)\otimes(\y-\x)=4\Id$, so the mean stress is $2\rho_0\Id$ with and without swaps.

\emph{Proof of Lemma~\ref{lem:bar}.} For separated $Q$, another swap can remove a sphere of the $40$-sphere patch of $\q$ ($129$ contacts) only from distance $\sqrt{14/3}$. There are $12$ such positions; each removes one sphere of the outermost shell, and they form $20$ maximal mutually separated subsets. In all $20$ cases the reduced patch ($36$ or $34$ spheres, containing the inserted sphere and the $21$ neighbors) has rigidity matrix of rank $3n-6$, computed exactly. Rigidity of a subframework that still contains these $22$ spheres determines the flex on them, so a bar flex $\uu$ of $\hcp_Q$ is a rigid-body motion on the inserted sphere and the neighbors of the removed spheres. Extend $\uu$ to the removed sites of each swap by that rigid-body motion. Every hcp contact joins two surviving spheres or has an end at a removed site of exactly one swap and its other end among that swap's removed spheres and their neighbors, so the extension is a bar flex of $\hcp$. The Delaunay cells of $\hcp$ are regular tetrahedra and octahedra with all edges contacts, each infinitesimally rigid (the octahedron by Dehn's theorem~\cite{Dehn1916}), and cells sharing a triangular face share three noncollinear points. Since the tiling is face-connected, the extension, and with it $\uu$, is one rigid-body motion. \qed

\emph{Proof of Theorem~\ref{thm:hcp}.} Saturation is Lemma~\ref{lem:saturation}; (F) and (R) are shown above. If only finitely many spheres move and $G=0$, summing $\omega f$ over a large ball gives zero, so the motion is a bar flex vanishing outside a finite set, hence zero; finite motions of finitely many spheres are then excluded by the argument of Ref.~\cite{RothWhiteley1981} (Theorem~5.7). For periodic $Q$ with any period lattice (necessarily a sublattice of the hcp lattice), Eq.~\eqref{eq:duality} and (R) give $\vv_\x+G\x=W\x+\cc$ with $W$ antisymmetric, and periodicity of $\vv$ forces $G=W$; finite motions follow from Theorem~4.2 of Ref.~\cite{ConnellyShenSmith2014}. For statistically homogeneous $Q$, the first-order statement is Theorem~\ref{thm:stationary}, and (K) is Proposition~\ref{prop:korn}(b). The contact graph is connected, because the translation of one connected component would otherwise be a bar flex that is not a rigid-body motion, contradicting (R). Theorem~\ref{thm:finite} then gives the statement on finite motions. \qed

\emph{Pairs of swaps.} Squared distances between swap sites are $\tfrac23$ (inserted spheres overlap), $1$ (shared removed sphere), $\tfrac53$, $3$, $4$ (touching removed spheres), $\tfrac83$ (non-touching, same column two layers apart), $\tfrac{11}3$ (touching or not, depending on the position), and from $\tfrac{14}3$ on always non-touching.

\emph{The flexible non-touching array.} Place the $C$ columns on a honeycomb lattice of edge $\sqrt3$ (two columns per cell $3\av_1,3\av_2$) and make the swap in every $A$ layer on one sublattice and in every $B$ layer on the other. The cell $3\av_1,3\av_2,2h\,\ez$ contains $14$ spheres and $54$ contacts; one third of the hcp spheres is removed. The swaps are pairwise non-touching, the packing is saturated and has a positive force-balanced isotropic stress, but its rigidity matrix at fixed lattice has exact rank $37=3\cdot14-5$. Along each of the two periodic bar flexes every contact length is $\sqrt{1+t^2|\Delta|^2}$, so the packing is not collectively jammed. In exhaustive searches over small cells every flexible non-touching array contained pairs at both distances $\sqrt{8/3}$ and $\sqrt{11/3}$; this is evidence, not a theorem.

\section{Proof of translation-invariant strict jamming to first order}
\label{app:stationary}

Let $X$ be statistically homogeneous with number density $\rho$, Palm expectation $\E^0$~\cite{DaleyVereJones2008}, and properties (F) and (R), where $\omega_{\min}\le\omega\le\omega_{\max}$ with $\omega_{\min}>0$ and the stress summed over the contacts in a ball $B_L$ is $c\,|B_L|\,\Id+O(L^{d-1})$, as for a crystal stress with local corrections of zero virial. Let $(\vv,G)$ be an admissible translation-invariant first-order motion with $\E^0|\vv_0|<\infty$; rescaling by the translation-invariant factor $1+|G|$ we may assume $|G|\le1$. Summing over contacts inside a ball $B_L$ and using force balance at all spheres whose contacts lie in $B_L$,
\begin{equation}
0\le\!\!\sum_{\x\sim\y\subset B_L}\!\!\omega f\le C\!\!\!\sum_{\x\in B_L\setminus B_{L-1}}\!\!\!|\vv_\x|+c\,|B_L|\tr G+CL^{d-1}|G|.
\label{eq:balance}
\end{equation}
By the Campbell formula the expectation of the first sum is $\rho|B_L\setminus B_{L-1}|\,\E^0|\vv_0|=O(L^{d-1})$. Dividing by $|B_L|$ gives $\E\tr G\ge0$, hence $\tr G=0$ almost surely. Then the right side of Eq.~\eqref{eq:balance} has expectation $O(L^{d-1})$. Since $\omega\ge\omega_{\min}$ and $f\ge0$, also $\E\sum_{\x\sim\y\subset B_L}f=O(L^{d-1})$. By the Campbell formula this expectation is at least $\tfrac12\rho\,|B_{L-1}|\,\E^0\sum_{\y\sim0}f_{0\y}$, so the Palm mean of $\sum_{\y\sim0}f_{0\y}$ vanishes, and all $f$ vanish almost surely. By (R), $\vv_\x=M\x+\cc$ with the translation-invariant random matrix $M=W-G$, $W$ antisymmetric. On the event $|M|\ge\varepsilon$ the spheres with $|\vv_\x|\le V$ lie in a slab of width of order $V/\varepsilon$, so their number in $B_L$ is $O(L^{d-1})$, while by the Campbell formula their expected number is $\rho|B_L|\Prob^0(|\vv_0|\le V,\,|M|\ge\varepsilon)$. Letting $L\to\infty$ and then $V\to\infty$ gives $M=0$ almost surely. This proves Theorem~\ref{thm:stationary}.

For hcp swap arrays (F) and (R) are Lemmas~\ref{lem:stress} and \ref{lem:bar}. For fcc swaps they are Lemmas~\ref{fccx:lem:stress} and \ref{fccx:lem:bar}, also in the versions for swap lattices; see Appendix~\ref{app:fccx}. For the planar swap (F) is Lemma~\ref{plx:lem:exact} and (R) is Corollary~\ref{plx:cor:bar}.

\emph{Single realizations.} For an admissible motion of $\hcp_Q$ with bounded velocities, Eq.~\eqref{eq:balance} gives $\tr G=0$ and a vanishing mean opening rate. Repeating the argument with positive stresses whose mean stress is $2\rho_0\Id+\eta\Psi$, for every traceless symmetric $\Psi$ and both signs of small $\eta$, gives $\tr(G\Psi)=0$: the symmetric part of $G$ vanishes. Such stresses exist. In $\hcp$ the weights $a_k$ on the in-plane contacts of direction $k=1,2,3$, and $b+c_j$ ($b-c_j$) on the contacts of the spheres of the even layers with the layer above (below) that have the horizontal direction $j=1,2,3$, are force balanced if $c_1+c_2+c_3=0$, and their mean stresses span all symmetric tensors. Deleting the removed spheres of a swap leaves a load with zero net force and torque on their neighbors, which weights on the rigid reduced patch balance; these corrections are bounded and have zero virial. By the projection example of Appendix~\ref{app:defs} this is the strongest statement about bounded motions of a single infinite packing.

\section{Finite-amplitude motions and the Korn inequality}
\label{app:korn}

In Definition~\ref{def:stationary}(b) the modulus makes the displacements uniformly bounded. Every motion whose nonaffine speeds $|\dot\uu_\x|$ and deformation rate $|\dot A|$ are bounded by a constant is of this form, and so is every continuous motion of a periodic packing with periodic displacements. The restriction is the uniform modulus, not the speed: $\uu_\x(t)=\sqrt t\,\cc$ has unbounded speed and is admitted. Motions without a uniform modulus are not considered here.

\emph{Property (K).} For a displacement field $\uu$ and a symmetric matrix $F$ put $\Delta_{\x\y}=F(\y-\x)+\uu_\y-\uu_\x$ and $f_{\x\y}=\Delta_{\x\y}\cdot(\y-\x)$, and write $\overline\sum$ for the mean per unit volume of a sum over contacts. A statistically homogeneous packing has property (K) if it satisfies a \emph{Korn inequality} with some constant $K$, that is, the bound
\begin{equation}
\overline{\sum}\,|\Delta|^2\le K\,\overline{\sum}\,f^2
\label{eq:korn}
\end{equation}
for all $(\uu,F)$ that are jointly invariant in law with the packing under translations and have finite second moments. It is the quantitative form of (R) and the discrete analog of Korn's inequality~\cite{Korn1909,Horgan1995}; it is not a spectral gap, since both sides vanish at the same rate for long-wavelength modes.

\emph{Sketch of the proof of Theorem~\ref{thm:finite}.} Let the weights of (F) lie between $\omega_{\min}$ and $\omega_{\max}$. Write $A(t)=R(t)(\Id+F)$ with a rotation $R(t)$ and symmetric $F$, and remove $R(t)$; the reference packing stays $X$. Nonoverlap at contacts gives $f\ge-\tfrac12|\Delta|^2$, force balance gives $\overline\sum\,\omega f=c\,\E\tr F$, and $\det(\Id+F)\le1$ gives $\tr F\le|F|^2$. With a deterministic bound $\delta\ge\sup|\Delta|$ this yields $\overline\sum\,\omega f^2\le2\delta\,\overline\sum\,\omega|\Delta|^2$, so by Eq.~\eqref{eq:korn}, which gives $\overline\sum\,\omega|\Delta|^2\le(K\omega_{\max}/\omega_{\min})\,\overline\sum\,\omega f^2$, we get $\Delta\equiv0$ as soon as $\delta<\omega_{\min}/(2K\omega_{\max})$. Since the contact graph is connected, the motion is then a rigid-body motion. Thus the motion is trivial for small times. If $X_\tau$ is obtained from $X$ by a rigid-body motion, the modulus bounds $|F|$ (Frobenius norm) and all relative displacements at contacts at later times $t$ by $3m(t-\tau)$, with $X$ still as reference, so steps of fixed length cover $[0,1]$. The full proof will be made available upon publication, together with the exact certificates (see Data availability).

\begin{proposition}
\label{prop:korn}
\textup{(a)} $\hcp$ satisfies Eq.~\eqref{eq:korn} with $K=10$. \textup{(b)} Every statistically homogeneous separated swap array $\hcp_Q$ satisfies it with $K=763$.
\end{proposition}

\emph{Sketch of proofs.} (a) In scaled coordinates both quadratic forms are rational, and $\sum(10f^2-|\Delta|^2)$ equals a sum over lattice translates of one quadratic form $w^{\mathsf T}Mw$ in the strain and the displacement differences within a $2\times2\times2$ block of unit cells. The $51\times51$ matrix $M$ is positive definite, with entries that are integers divided by $432$; it was found by semidefinite programming and verified exactly by two independent programs (coefficient matching and an exact $LDL^{\mathsf T}$ factorization). The optimal constant is near $8$. (b) Let $\Pi$ be the reduced patch of a swap; see Appendix~\ref{app:hcp}. The field $F\x+\uu_\x$ on $\hcp_Q$ is extended to the three removed sites of the swap by the rigid-body motion that fits it best on $\Pi$ in the least-squares sense; $\tilde f$ denotes the rates of the extended field on the $30$ hcp contacts between the removed sites and $\Pi$. On each of the $20$ reduced patches
\begin{align}
\sum_{\text{inserted}}|\Delta|^2&\le\tfrac1{10}\sum_{\text{hcp}}|\Delta|^2+16\sum_{\Pi}f^2,\label{eq:patch1}\\
\sum_{\text{removed}}\tilde f^2&\le18\sum_{\Pi}f^2,\label{eq:patch2}
\end{align}
with sums over the six contacts of the inserted sphere, the hcp contacts in $\Pi$ and all contacts in $\Pi$, and each contact lies in at most three patches. Summing over the swaps and applying (a) to the extended field gives $K=(1+\tfrac3{10})\cdot10\cdot(1+18\cdot3)+16\cdot3=763$. Equations~\eqref{eq:patch1} and \eqref{eq:patch2} and the multiplicity were verified in exact arithmetic by two independent programs; the best constants are about $15.9$ and $17.8$. The constant $763$ is far from optimal; only its finiteness matters. For the weights $\tfrac12\le\omega\le3$ of these arrays, $K\omega_{\max}/\omega_{\min}=4578$ in the proof of Theorem~\ref{thm:finite}. The full proofs will be made available upon publication, together with the exact certificates (see Data availability).

\emph{Other packings.} The argument for hcp swap arrays, Proposition~\ref{prop:korn}(b), has a general form. Let a packing arise from a periodic packing, the host, by replacing finite groups of spheres such that (i) every group has a patch, a finite set of spheres of the packing that is infinitesimally rigid, contains host contacts whose directions span space, and contains the inserted spheres of the group and every sphere that touches one of them or, in the host, a removed sphere of the group; (ii) removed spheres of different groups do not touch; and (iii) up to translations there are finitely many kinds of patches.

\begin{proposition}
\label{prop:kornswitch}
\textup{(a)} A periodic packing with property \textup{(R)} satisfies Eq.~\eqref{eq:korn} with a finite constant. \textup{(b)} For fcc the constant is $8$, and no smaller constant will do. \textup{(c)} A statistically homogeneous packing that arises as in \textup{(i)--(iii)} from a host with a Korn inequality satisfies Eq.~\eqref{eq:korn}, with a constant that depends only on the host and on the kinds of patches. \textup{(d)} Part \textup{(c)} and Theorem~\ref{thm:finite} apply to the arrays of fcc swaps of Theorem~\ref{fccx:thm}, to statistically homogeneous random subsets of the two swap lattices of Appendix~\ref{app:fccx}, and to the planar swap with arbitrary fillings.
\end{proposition}

\emph{Sketch of proofs.} (a) For a wave $\mathbf{w}_\x=\av_\x e^{i\q\cdot\x}$ with periodic amplitude $\av_\x$ let $\kappa(\q)$ be the largest ratio of $\sum|\Delta|^2$ to $\sum|f|^2$ over a cell. By (R) the contact network has no zero-frequency wave other than the uniform translations, so $\kappa$ is finite and continuous away from $\q=0$. As $\q\to0$ a sequence with $\sum|f|^2\to0$ at fixed $\sum|\Delta|^2$ would converge to a uniform strain with a periodic corrector that changes no contact length, which (R) excludes. A translation-invariant field is split into its mean over translations, a periodic field with a strain, and a remainder to which the bound on $\kappa$ applies after truncation to a large box. Conversely, a wave with $f=0$ violates Eq.~\eqref{eq:korn}; this is why the packing $P_{10}$ of Appendix~\ref{app:defs} has no Korn inequality.
(b) Every fcc contact is an edge of exactly one regular tetrahedron with vertices $\x$, $\x+\av_1$, $\x+\av_2$, $\x+\av_3$, where the $\av_k$ are primitive lattice vectors. On such a tetrahedron a wave with constant amplitude $\av$ is affine with the rank-one gradient $\av\otimes\mathbf{g}$, $\mathbf{g}\cdot\av_k=e^{i\q\cdot\av_k}-1$. With $r_i=|a_i||g_i|$ one finds
\begin{align}
8\sum|f|^2-\sum|\Delta|^2\ge{}&4|\av\cdot\mathbf{g}|^2+4|\av\cdot\bar{\mathbf{g}}|^2\nonumber\\
&-2\sum_ir_i^2+4\sum_{i<j}r_ir_j ,
\end{align}
and the right side is nonnegative by an elementary inequality for three complex numbers. A uniform strain has a ratio of at most $4$. The constant $8$ is approached by the shear wave along $[110]$ with polarization $[1\bar10]$ at long wavelength.
(c) Extend a field to the removed spheres of every group by the rigid-body motion that fits it best on the patch, and apply the host inequality to the extended field. Because the patch is rigid, the rates of the extended field at the removed spheres and the relative displacements at the inserted spheres are bounded by the rates in the patch, as in Eqs.~\eqref{eq:patch1} and \eqref{eq:patch2}; these are inequalities between quadratic forms in finitely many variables, and they hold with some constants because the right sides vanish only where the left sides do. If a contact lies in at most $m$ patches,
\begin{equation}
K=(1+\varepsilon m)\,K_0\,(1+C_2m)+C_1m
\label{eq:kornK}
\end{equation}
with the host constant $K_0$ and the patch constants $\varepsilon$, $C_1$, $C_2$ in the places of $\tfrac1{10}$, $16$, $18$.
(d) For the fcc swaps the host is fcc and the patch is the rigid patch of Lemma~\ref{fccx:lem:bar} (see Table~\ref{fccx:tab:cert}): it belongs to the packing for every admissible array and contains the pair and the $36$ neighbors of the removed sites. For the planar swap the host is the all-sparse packing, which has (R) by Corollary~\ref{plx:cor:bar}, and the patch of a cell $(i,j)$ with the dense filling is the rigid frame of Lemma~\ref{plx:lem:frame} based at the cell $(i,j-1)$; it contains every disk that touches a disk of either filling of that cell. The statements for the planar swap use (F) for arbitrary fillings; see Lemma~\ref{plx:lem:exact}. In all these packings the contact graph is connected, because (R) holds (see the proof of Theorem~\ref{thm:hcp} in Appendix~\ref{app:hcp}). No new certificate is needed. In floating point, Eq.~\eqref{eq:kornK} gives $K\approx800$ for fcc swaps in arbitrary orientations ($m=3$, $C_2\approx27$) and $K\approx7\times10^5$ for the planar swap, whose host has $K_0\approx670$; on periodic samples the actual constants are near $21$ and $600$. The full proofs will be made available upon publication, together with the exact certificates (see Data availability).

\section{The fcc and planar swaps}
\label{app:other}

We give the coordinates of the fcc and planar swaps of Sec.~\ref{sec:other}. Random arrays of fcc swaps and arbitrary assignments of the planar swap follow in Appendices~\ref{app:fccx} and \ref{app:plx}.

\emph{Face-centered cubic.} Let the fcc centers be $\q/\sqrt2$ with $\q\in\Z^3$ of even coordinate sum. The dense filling consists of the eight sites $(0,1,1)$, $(0,2,0)$, $(0,2,2)$, $(0,3,1)$, $(1,0,1)$, $(1,1,0)$, $(1,1,2)$, $(1,2,1)$; the sparse filling replaces them by $(\tfrac35,\tfrac45,1)$ and $(\tfrac25,\tfrac{11}5,1)$, which touch each other and the sites $(0,0,0)$, $(0,0,2)$, $(2,1,1)$ and $(-1,2,1)$, $(1,3,0)$, $(1,3,2)$, respectively. The lattice of swap sites is generated by $(4,0,0)$, $(0,6,0)$, $(0,0,8)$. The stress correction of one swapped site is supported on $352$ contacts among $100$ sites around it; at most two corrections reach one contact, the weights of lattice contacts stay between $157/193$ and $8147/2702$, and the seven contacts of a pair carry $525/193$ (see Table~\ref{fccx:tab:cert}). The backbone ($88$ spheres per cell) contains $152$ tetrahedra and $70$ octahedra per cell, of which $220$ form a face-connected family that covers all backbone spheres and whose closed-walk translations generate the period lattice.

\emph{Disks in the plane.} With $\zeta=e^{i\pi/3}$, $f=\tfrac56-\tfrac{\sqrt{11}}6i$ and $g=\zeta f$, the period vectors are $A=3-2\zeta+f+g$ and $B=3\zeta-f+g$. The backbone is $\{0,\zeta,1,1+\zeta,2\zeta,1+2\zeta,2+\zeta,2+2\zeta,3\zeta,1+3\zeta,3+\zeta,A+2\zeta-1,3+\zeta+g,2+2\zeta+g\}$, the dense filling is $\{1+f,\,1+f+g,\,1+f+g+\zeta^{-1}\}$, and the sparse filling is $\{2,\,2+f\}$. Eleven edge-sharing equilateral triangles on twelve backbone disks form one rigid body; with the two remaining backbone disks a Bloch mode has seven unknowns and eight contact equations. The stress is a periodic stress of the all-sparse packing plus a finite correction for every cell with the dense filling.

All data of this appendix were computed in exact arithmetic; the exact certificates will be made available upon publication (see Data availability).

\section{Random arrays of fcc swaps}
\label{app:fccx}

Coordinates are those of Appendix~\ref{app:other}, and distances are in sphere diameters. A \emph{swap} $s$ is an image of the reference swap under a symmetry of the fcc lattice. It consists of a set $R_s$ of eight removed sites and of the touching pair that replaces them. Four of the $48$ point symmetries map the reference swap to a translate of itself, so there are $12$ orientations. The \emph{center} of a swap is the midpoint of its pair, $(\tfrac12,\tfrac32,1)$ for the reference swap. Squared center distances $d^2$ are multiples of $\tfrac14$, and integers for equal orientations. $N_s$ is the set of the $36$ sites outside $R_s$ that touch a site of $R_s$. For a set $Q$ of swaps, $\fcc_Q$ is the fcc packing with all $R_s$ removed and all pairs inserted. We call $Q$ \emph{separated} if $d^2>45/4$ for all pairs of swaps; the next possible value is $47/4$, a distance of $3.43$.

\begin{theorem}[fcc swap arrays]
\label{fccx:thm}
Let $Q$ be a separated set of fcc swaps in arbitrary orientations. Then $\fcc_Q$ is a saturated packing with force balance \textup{(F)} and bar rigidity \textup{(R)}. No finite set of its spheres can be moved while the others are fixed. If $Q$ is periodic, $\fcc_Q$ is strictly jammed for every cell, also against finite motions. If $Q$ is statistically homogeneous, $\fcc_Q$ has quantitative rigidity \textup{(K)} and is translation-invariantly strictly jammed, to first order and against finite motions. For swaps of equal orientation all this holds already if $d^2>10$ for all pairs.
\end{theorem}

The proof has the three steps of Sec.~\ref{sec:hcp}. Statements marked \emph{exact} are finite computations in integer and rational arithmetic, in the coordinates $5\q$. Unless stated otherwise they were checked by a program that shares no code with the one that produced the certificates (see Table~\ref{fccx:tab:cert}). The exact certificates and the programs will be made available upon publication (see Data availability).

\begin{table}[t]
\caption{Exact certificates for arrays of fcc swaps. The rigid patch has $n$ spheres, including the pair, and $m$ contacts, and its rigidity matrix has rank $3n-6$. Over all admissible arrays the weight of a lattice contact lies between $\omega_{\min}$ and $\omega_{\max}$; $\omega_{\mathrm p}$ is the weight of the contacts of a pair. Lattices are labeled by their number of sites per swap. In the last row the stress correction has a larger support, $96$ spheres with $309$ contacts.}
\label{fccx:tab:cert}
\begin{ruledtabular}
\begin{tabular}{lccccc}
array & $n$ & $m$ & $\omega_{\min}$ & $\omega_{\max}$ & $\omega_{\mathrm p}$ \\
\hline
any orientation, $d^2>\tfrac{45}4$ & 70 & 241 & $\tfrac{2}{35}$ & $\tfrac{243}{70}$ & $\tfrac{20}{7}$ \\[2pt]
equal orientation, $d^2>10$ & 88 & 335 & $\tfrac{4}{13}$ & $\tfrac{1373}{364}$ & $\tfrac{5}{2}$ \\[2pt]
lattice, $96$ sites & 102 & 391 & $\tfrac{157}{193}$ & $\tfrac{8147}{2702}$ & $\tfrac{525}{193}$ \\[2pt]
lattice, $24$ sites & 74 & 231 & $\tfrac{186}{415}$ & $5$ & $\tfrac{209}{83}$ \\
\end{tabular}
\end{ruledtabular}
\end{table}

\begin{lemma}[Saturation]
\label{fccx:lem:sat}
If $d^2>10$ for all pairs of swaps in $Q$, then removed sites of different swaps neither coincide nor touch, $\fcc_Q$ is a packing, and every point of space is within distance $\sqrt{41/50}$ of a center.
\end{lemma}

\emph{Proof.} Two swaps with a common removed site or with touching removed sites have $d^2\le10$ (exact enumeration). A sphere of a pair is closer than $1$ only to sites of its own swap (exact), and pairs of different swaps are more than $\sqrt{10}-1$ apart, so $\fcc_Q$ is a packing. For a single swap the largest hole has squared radius $41/50$ (exact: a subdivision bounds the hole radius below $1$ near the swap, and all empty circumspheres are then enumerated). Now let $r^2>41/50$ and let $\mathbf p$ be at distance at least $r$ from all centers of $\fcc_Q$. The set $S$ of fcc sites closer than $r$ to $\mathbf p$ is not empty, because the covering radius of fcc is $1/\sqrt2$, and all its sites are removed. $S$ is connected by contacts: for every unit vector some contact direction $\mathbf n$ has projection at least $1/\sqrt2$ on it, so a site $\x\in S$ with $|\mathbf p-\x|>1/\sqrt2$ has a neighbor $\x+\mathbf n$ with $|\mathbf p-\x-\mathbf n|^2\le|\mathbf p-\x|^2+1-\sqrt2\,|\mathbf p-\x|<|\mathbf p-\x|^2$; and the sites within $1/\sqrt2$ of $\mathbf p$ touch one another or are the six vertices of an octahedron centered at $\mathbf p$. Since removed sites of different swaps do not touch, $S\subset R_s$ for one swap $s$. Then $\mathbf p$ is at distance at least $r$ from all centers of the packing with the single swap $s$, a contradiction. \qed

\begin{lemma}[Stress]
\label{fccx:lem:stress}
There is a rational correction $\chi$ of the uniform fcc weights, supported on the $234$ contacts among $68$ sites around the reference swap, such that for every separated $Q$ the weights $\omega=1+\sum_{s\in Q}\chi_s$ on the contacts between surviving sites and $20/7$ on the seven contacts of each pair are force balanced, with $2/35\le\omega\le243/70$ and mean stress $2\rho_0\Id$, $\rho_0=\sqrt2$. Here $\chi_s$ is the image of $\chi$ at the swap $s$.
\end{lemma}

\emph{Proof.} The $68$ sites are the surviving sites within distance $2.3$ of the center; they contain $N_s$, and no other swap of a separated set removes any of them (exact). So the support of every $\chi_s$ consists of contacts of $\fcc_Q$. For one swap the weights $1+\chi$ and $20/7$ are force balanced (exact). At a surviving site the uniform fcc forces cancel, and for every swap the missing forces from $R_s$ are balanced by $\chi_s$ and by the contacts of its pair; since the $R_s$ are disjoint, these contributions add. The correction takes both signs, $-33/35\le\chi\le2$, and is negative on $94$ contacts. The bounds therefore require the worst case over all separated sets: a given contact lies in the support of at most $468$ swaps, and the extreme values of $\sum\chi_s$ over all mutually separated subsets of these were found by exhaustive search (exact). The minimum $2/35$ is attained by a single swap. The mean stress is that of fcc by the virial argument of Appendix~\ref{app:hcp}, applied to the difference between the single-swap weights and the fcc weights on the union of both contact graphs; as there, the stress summed over a ball $B_L$ is $2\rho_0|B_L|\Id+O(L^2)$. \qed

\begin{lemma}[Bar rigidity]
\label{fccx:lem:bar}
For separated $Q$, every bar flex of $\fcc_Q$ is a rigid-body motion.
\end{lemma}

\emph{Proof.} The pair and the $68$ sites of Lemma~\ref{fccx:lem:stress} form a framework with $70$ spheres and $241$ contacts whose rigidity matrix has rank $204=3\cdot70-6$ (exact). It is contained in $\fcc_Q$, so a bar flex $\uu$ of $\fcc_Q$ agrees on it with a rigid-body motion $M_s$. Extend $\uu$ to $R_s$ by $M_s$, for every $s$. By Lemma~\ref{fccx:lem:sat} an fcc contact joins two surviving sites, two sites of the same $R_s$, or a site of $R_s$ and a site of $N_s$, so the extension is a bar flex of fcc. The Delaunay cells of fcc are regular tetrahedra and octahedra with all edges contacts, and the tiling is face-connected; as in the proof of Lemma~\ref{lem:bar} the extension is one rigid-body motion $M$. Hence $\uu=M$ on all sites, and on the pairs because $M_s=M$. \qed

\emph{Proof of Theorem~\ref{fccx:thm}.} Saturation, (F) and (R) are the three lemmas. The remaining statements follow from (F) and (R) word for word as in the proof of Theorem~\ref{thm:hcp} (see Appendix~\ref{app:hcp}), with Theorems~\ref{thm:stationary} and \ref{thm:finite} and with Proposition~\ref{prop:kornswitch} for (K). For equal orientation and $d^2>10$ the same steps apply with $86$ sites; see the second row of Table~\ref{fccx:tab:cert}. \qed

\emph{Failure at short distances.} Three swaps with centers $(\tfrac52,8,\tfrac32)$, $(3,\tfrac{21}2,\tfrac92)$, $(\tfrac{11}2,\tfrac{15}2,4)$ and pairs along $(1,0,7)$, $(0,7,1)$, $(7,-1,0)$, at mutual distance $\sqrt{31}/2\approx2.784$, form a packing in which the site $(4,9,3)$ has lost six of its twelve neighbors, two to each swap. Its six remaining contact directions $\mathbf n$ satisfy $\mathbf n\cdot\mathbf u\le0$ for $\mathbf u=(-1,-1,1)$, so this sphere can be moved along $\mathbf u$: the packing is not locally jammed (exact). An exact enumeration, not re-implemented independently, shows that no set of swaps with $d^2\ge8$ for all pairs frees a sphere in this way.

\emph{Intermediate distances.} For $8\le d^2\le45/4$, that is, for distances from $2\sqrt2$ to $3.354$, we found no failure in floating-point tests: all pairs, all $212$ triples in which one swap has touching removed sites with both others, $700$ random sequential arrays with $7762$ swaps, and $3000$ dense clusters. Whether distance $2\sqrt2$ suffices is open. In this range removed sites of different swaps can touch (up to $d^2=10$), Lemma~\ref{fccx:lem:sat} does not apply (the largest squared hole radius found is $0.861$), and a certificate would need stress corrections that depend on the neighboring swaps.

\emph{Equal orientation.} The theorem covers $d^2\ge11$. At $d^2=7$ it fails in a different way: four swaps at the translations $0$, $(1,2,3)$, $(1,2,-3)$, $(2,4,0)$ of the reference swap carry a positive stress, every pair of them is strictly jammed, and no sphere is freed, but the array has a bar flex (numerical). This is the analog of the flexible non-touching swap array of Appendix~\ref{app:hcp}. For $d^2\ge8$ no failure was found in $400$ random arrays and $700$ dense clusters.

\emph{Swap lattices.} If the swaps are restricted to the points of a lattice $\Lambda$, only swaps of $\Lambda$ have to be guarded against, and the worst case of the stress is that all overlapping swaps are present. With this change the three lemmas hold for every subset of $\Lambda$ (exact; see Table~\ref{fccx:tab:cert}) for the lattice of Sec.~\ref{sec:other}, with basis $(4,0,0)$, $(0,6,0)$, $(0,0,8)$ and $96$ sites per swap, and for the lattice with basis $(3,1,0)$, $(0,0,4)$, $(0,4,2)$ and $24$ sites per swap. For both, every assignment therefore has all properties stated in Theorem~\ref{fccx:thm}. On the second lattice nearest swaps have $d^2=5$, the packing with every site swapped keeps $18$ of $24$ spheres, and independent swaps give $S(0)=6p(1-p)/(4-p)$, about $0.43$ at $p=\tfrac12$. The theorem itself allows $39$ sites per swap [basis $(-3,3,-2)$, $(-2,3,3)$, $(-2,-3,3)$]. Numerically, six lattices with $20$ sites per swap pass for all subsets tested, and no lattice with fewer sites and one swap site per cell is strictly jammed when every site is swapped; the six lattices have touching removed sites and are not certified.

\begin{table}[t]
\caption{Families of merged fcc swaps: $k$ (or $k_1\times k_2$) swaps of equal orientation at the integer combinations of the listed translations of the reference swap, with coefficients from $0$ to $k-1$ (or $k_i-1$). The counts for S2 fit all computed sizes.}
\label{fccx:tab:fam}
\begin{ruledtabular}
\begin{tabular}{llcc}
family & translations & removed & inserted \\
\hline
A & $(0,0,2)$ & $6k+2$ & $2k$ \\
B & $(-1,2,-1)$ & $6k+2$ & $2k$ \\
C & $(-1,1,-2)$ & $7k+1$ & $2k$ \\
D & $(-1,3,0)$ & $7k+1$ & $2k$ \\
S1 & $(0,0,2)$, $(-1,2,-1)$ & $4k_1k_2+2k_1+2k_2$ & $2k_1k_2$ \\
S2 & $(0,0,2)$, $(-1,3,0)$ & $5k_1k_2+k_1+2k_2$ & $2k_1k_2$ \\
\end{tabular}
\end{ruledtabular}
\end{table}

\emph{Families.} Swaps of equal orientation that share removed sites merge into one larger defect. Table~\ref{fccx:tab:fam} lists the chains and sheets of this kind that are saturated and strictly jammed. For the chains this is numerical for $k\le6$ ($k\le5$ and the infinite column for A), and for $k=2,3,4$ each member has an exact certificate in infinite fcc, a positive rational force-balanced stress and a rigid patch that contains all neighbors of the removed sites (checked by an independent exact verifier). The sheets are numerical, for $k_1,k_2\le3$. The inserted spheres of the reference swap are the mirror images of the sites $(1,0,1)$ and $(2,-1,1)$ in the plane $x=2y$; family S1 lies in this $\{210\}$ plane. A proof for all sizes and the random placement of larger members are open.

\emph{Finite motions.} The rigid patch of Lemma~\ref{fccx:lem:bar} lies in $\fcc_Q$ for every admissible $Q$ and contains the pair, its six neighbors and $N_s$; removed sets of different swaps do not touch, and spheres of different pairs are at least $2.2$ apart. So $\fcc_Q$ arises from fcc as required in Proposition~\ref{prop:kornswitch}(c), with at most $3$, $4$, $2$, $5$ patches per contact for the four rows of Table~\ref{fccx:tab:cert}. On periodic samples the Korn constants are near $21$ for separated arrays and between $23$ and $57$ for the two lattices (floating point).

\section{The planar swap for arbitrary assignments}
\label{app:plx}

We use the notation of Appendix~\ref{app:other}. The cell $(i,j)$ is the translate of the reference cell by $iA+jB$, and $T$ denotes the eleven backbone disks of a cell at positions $a+b\zeta$ with integers $a$, $b$ (the first eleven of the list in Appendix~\ref{app:other}).

\begin{lemma}[Rigid frames]
\label{plx:lem:frame}
For each of the eight choices of fillings of the cells $(0,0)$, $(0,1)$, $(0,2)$, all disks of these three cells together with the disks $T$ of the cells $(1,0)$, $(1,1)$, $(1,2)$, with all contacts among them, form an infinitesimally rigid framework.
\end{lemma}

This is an exact computation. The frames have $n=81$ to $84$ disks and $168$ to $181$ contacts. Coordinates are kept in $\mathbb{Q}(\sqrt3,\sqrt{11})$, contacts are identified by the exact test $|\x-\y|^2=1$, and the rank of the rigidity matrix is computed modulo two $61$-bit primes for which $3$ and $11$ are squares. This is a lower bound for the rank, and it equals the largest possible value $2n-3$ in all eight cases.

\begin{corollary}[Bar rigidity]
\label{plx:cor:bar}
For every assignment of fillings to the cells, every bar flex of the planar packing is a rigid-body motion.
\end{corollary}

\emph{Proof.} The backbone is present in every assignment, so for every cell $(i,j)$ the translate of a frame of Lemma~\ref{plx:lem:frame} by $iA+jB$, with the fillings of the cells $(i,j)$, $(i,j+1)$, $(i,j+2)$, is a subframework of the packing, and a bar flex is a rigid-body motion on it. The frames at $(i,j)$ and $(i,j+1)$ share two cells, and the frames at $(i,j)$ and $(i+1,j)$ share three translates of $T$. Two rigid-body motions of the plane that agree on two points are equal, so all frames carry the same rigid-body motion, and every disk belongs to a frame. \qed

\begin{lemma}[Saturation and stress]
\label{plx:lem:exact}
For every assignment the planar packing is saturated, with squared hole radius at most $(7+\sqrt{33})/18$, and has property \textup{(F)}: the mean stress is the same for all assignments, and all weights lie between $t_*$ and $U_*$ times the mean weight of the all-sparse packing, where $t_*=\tfrac{84699}{21284}-\tfrac{484877}{702372}\sqrt{33}\approx0.0138$ and $U_*=-\tfrac{4527}{1252}+\tfrac{14931}{13772}\sqrt{33}\approx2.61$.
\end{lemma}

\emph{Proof.} All tests are exact in $\mathbb{Q}(\sqrt3,\sqrt{11})$. Filling positions of different cells, of either type, are at least $\sqrt7$ apart. So no two disks overlap, and the contacts are the $30$ backbone contacts per cell and the $11$ or $6$ contacts of each dense or sparse filling. We first consider saturation. For the all-dense and the all-sparse packing we list the Delaunay cells, $32$ and $30$ per period cell, each inscribed in a circle with no center inside. Their areas add up to $\mathcal A$, so the lists are complete, and the largest squared circumradii are $(15+\sqrt{33})/32$ and $(7+\sqrt{33})/18$. For any assignment, an open disk of radius at most $1$ without centers contains filling positions of at most one cell. It is then also free of centers in the uniform packing with the filling of that cell, so its radius is at most the larger of the two values. We now turn to the stress. The weights are those of a periodic stress of the all-sparse packing, changed near every dense cell, that is, every cell with the dense filling, by a fixed correction on $39$ backbone contacts of that cell and of its neighbors in the directions $(0,-1)$ and $(1,0)$, with fixed weights on the $11$ contacts of the filling. The all-sparse stress is force balanced and isotropic, and the change caused by one dense cell exerts zero net force on every disk. The correction acts on backbone contacts only, so the changes of different cells add. Each has zero virial, so the mean stress does not depend on the assignment. The cells are assigned freely, so the extreme weights of a backbone contact occur when exactly the negative, or exactly the positive, corrections are present; over all contacts they are $t_*$ and $U_*$. \qed

The stress was found by a linear program that maximizes the smallest weight; the $46$ constraints that are active at its solution determine all weights, which lie in $\mathbb{Q}(\sqrt{33})$.

No periodicity or Bloch decomposition is used. By Lemma~\ref{plx:lem:exact} and Corollary~\ref{plx:cor:bar}, properties (S), (F) and (R) hold for every assignment, and their consequences follow as for the hcp swap: no finite set of disks can be moved, periodic assignments are strictly jammed for every cell, and independent random fillings are translation-invariantly strictly jammed to first order; see Theorem~\ref{thm:stationary}. They are also translation-invariantly strictly jammed against finite motions (see Theorem~\ref{thm:finite} and Proposition~\ref{prop:kornswitch}): the two disks of the sparse and the three disks of the dense filling of the cell $(i,j)$ touch only each other and backbone disks of the cells $(i,j)$, $(i,j-1)$ and, among the eleven disks $T$, of $(i+1,j)$, all of which belong to the frame based at $(i,j-1)$.

\emph{Numerical checks.} All $7$ assignments on the $2\times2$ torus and all $64$ on the $3\times3$ torus, counted up to translations, are strictly jammed and saturated, with squared hole radius at most $0.708$.

\emph{No further filling numbers.} We removed the filling of one cell, alone or with one or two of the eight backbone disks around the cavity, and enumerated all fillings that can be built disk by disk, each new disk touching two disks present, until no disk fits. Each filling was tested in a $3\times3$ torus. The original cavity has five saturated fillings, of which only the sparse and the dense filling are strictly jammed. With one backbone disk removed ($8$ cases) every strictly jammed filling has three or four disks, and with two removed ($28$ cases) four or five: the particle numbers of the sparse and the dense filling again. So the planar swap did not extend to a family with larger $\Delta N$ (numerical, exhaustive within this class). Three variants with the particle number of the sparse filling exist, in which one backbone disk next to the cavity is displaced by $1/\sqrt3$; they do not change the number variance.

\emph{Positions.} The swap is tied to its cell lattice, and a host in which it could be placed at arbitrary positions is not known. The triangular lattice is no such host: a disk that touches two disks of the triangular lattice lies on a lattice site, so fillings of a vacancy cluster that are built disk by disk only restore sites.

\section{Contact budget of the defects}
\label{app:budget}

Consider a periodic packing $P$ with $N$ spheres and $M$ contacts per cell. Modulo trivial motions the first-order motions $(\vv,G)$ of Sec.~\ref{sec:defs} form a space $U$ of dimension $n=dN+d(d-1)/2$, and the opening rates $f_e$ of the contacts $e$ and $\tau=\tr G$ are linear functionals on $U$. $P$ is strictly jammed to first order exactly if the periodic forms of (R) and (F) of Sec.~\ref{sec:mechanism} hold: (R) the $f_e$ span the dual space of $U$, and (F) there are weights $\omega_e>0$ with $\sum_e\omega_ef_e=\tau$: sufficiency is Eq.~\eqref{eq:duality}, and necessity follows from Stiemke's lemma~\cite{RothWhiteley1981,DonevJCP2004}. Let $s$ be the number of independent self-stresses, that is, of weights of any sign with $\sum_e\omega_ef_e=0$, and $\varphi$ the number of independent floppy modes, $f_e=0$ for all $e$. Rank and nullity give $M-n=s-\varphi$~\cite{Maxwell1864,Calladine1978,LubenskyEtAl2015}, so a strictly jammed packing has
\begin{equation}
s=M-n\ge0
\end{equation}
\emph{redundant contacts}. It is \emph{isostatic on the cell} if $s=0$ and overconstrained if $s>0$; its mean contact number is $\bar Z=2M/N=2d+[d(d-1)+2s]/N$. For a set $A$ of spheres let $c(A)$ be the number of contacts with at least one end in $A$, and $\kappa(A)=c(A)-d|A|$. A \emph{replacement} exchanges $A$ for a set $A'$, possibly empty, with all other spheres $B\ne\emptyset$ fixed. Its \emph{budget} is $\beta=\kappa(A)-\kappa'(A')$, with $\kappa'$ counted in the new packing.

\begin{theorem}[Contact budget]
\label{bud:thm}
Let $P=B\cup A$ be strictly jammed and let $P'=B\cup A'$ be a packing with the same cell.
\textup{(a)} $M'-n'=s(P)-\beta$.
\textup{(b)} $P'$ has at least $\beta-s_A$ independent floppy modes, where $s_A=s(P)-s(B)\le\min\{s(P),\kappa(A)\}$ counts the self-stresses of $P$ that load contacts of $A$.
\textup{(c)} If $P'$ is strictly jammed, then $\beta\le s(P)$ and $s(P')=s(P)-\beta$.
\end{theorem}

Every replacement pays $\beta$ redundant contacts, and it must find them at the defect.

\begin{corollary}
\label{bud:cor}
\textup{(a)} In a strictly jammed packing that is isostatic on the cell, no replacement with $\beta>0$ leaves the packing strictly jammed; in particular no vacancy does.
\textup{(b)} Let $P$ and $P'$ be strictly jammed on a common cell, with $P'$ obtained from $P$ by $k$ replacements of budget at least $\beta>0$ such that spheres removed by different replacements do not touch in $P$ and spheres inserted by different replacements do not touch in $P'$. Then $k\beta\le s(P)$, hence
\begin{equation}
\label{bud:eq:density}
\frac kN<\frac{\bar Z-2d}{2\beta}.
\end{equation}
\end{corollary}

Equation~\eqref{bud:eq:density} does not depend on the choice of the cell. A density $\rho_Q$ of defects in a host of density $\rho_H$ thus requires $\bar Z\ge2d+2\beta\rho_Q/\rho_H$ for the host, and the packings of an ensemble with both fillings at finite density are overconstrained by a finite amount per sphere.

\begin{table}[t]
\caption{Budgets of the three swaps. $c$ and $c'$ are the numbers of contacts of the dense and of the sparse filling, including those with the backbone, $\kappa=c-d|A|$ and $\kappa'=c'-d|A'|$. The counts are exact; those of the hcp swap hold in cells at least three sites wide in both directions of the layer. By Theorem~\ref{bud:thm}, every swap lowers $s$ by $\beta$, for all assignments that are strictly jammed on a common cell; floating-point ranks confirm this in all cells tested.}
\label{bud:tab}
\begin{ruledtabular}
\begin{tabular}{lcccccc}
swap & spheres & $c$ & $c'$ & $\kappa$ & $\kappa'$ & $\beta$ \\
\hline
hcp & $3\to1$ & 33 & 6 & 24 & 3 & 21 \\
fcc & $8\to2$ & 79 & 7 & 55 & 1 & 54 \\
plane & $3\to2$ & 11 & 6 & 5 & 2 & 3 \\
\end{tabular}
\end{ruledtabular}
\end{table}

\emph{Our swaps.} The hcp swap removes $27$ contacts and $6$ degrees of freedom; see Table~\ref{bud:tab}. The hcp crystal has three redundant contacts per sphere, so the budget allows at most one swap per seven spheres; the separation rule of Sec.~\ref{sec:hcp} stays below this bound. The fcc crystal has the same redundancy, which allows at most one swap per $18$ spheres; numerically no swap lattice with fewer than $20$ sites per swap site is strictly jammed when every site is swapped (see Appendix~\ref{app:fccx}). On $m$ cells the planar host has $7m-1$ redundant contacts with the dense filling in all cells and $4m-1$ with the sparse filling in all cells; the bound is one swap per $7.3$ disks, and the host has one swap site per $17$. In the cells tested (floating-point ranks), the backbone with one site left empty satisfies (R) in all three cases. With all sites empty the planar backbone has one floppy mode, the strain mode of Sec.~\ref{sec:other}; what the three examples share is therefore $\beta>0$ and not a backbone that is rigid on its own.

\emph{Proof of Theorem~\ref{bud:thm}.} Removing $A$ removes $c(A)$ rows and $d|A|$ columns of the matrix of the $f_e$, so $M(P)-n(P)=M(B)-n(B)+\kappa(A)$, and likewise for $P'$ with $\kappa'(A')$. Subtracting gives (a), since $M-n=s$ for $P$. A self-stress of $B$, extended by zero, is a self-stress of $P$, and a self-stress of $P$ that vanishes on the contacts of $A$ is one of $B$. Hence $s_A\ge0$ is the dimension of the restrictions of the self-stresses of $P$ to the contacts of $A$, and with $\varphi(P)=0$ the two counts give $\varphi(B)=\kappa(A)-s_A\ge0$. The motions of $P'$ that restrict to floppy modes of $B$ form a space of dimension $\varphi(B)+d|A'|$, on which the $c'(A')$ contacts of $A'$ impose as many linear conditions: $\varphi(P')\ge\kappa(A)-s_A-\kappa'(A')=\beta-s_A$, which is (b). If $P'$ is strictly jammed, $\varphi(P')=0$ gives $\beta\le s_A\le s(P)$, and $s(P')=M'-n'=s(P)-\beta$. A floppy mode $u$ yields a finite unjamming motion: along $\x\mapsto\x+t(\vv_\x+G\x)$, with the sign of $u$ such that $\tr G\le0$, no contact closes, and the cell volume changes by the factor $\det(\Id+tG)=1+t\,\tr G-\tfrac{t^2}2[\tr G^2-(\tr G)^2]+O(t^3)$, which is below $1$ for small $t>0$ unless $G=0$. \qed

\emph{Proof of Corollary~\ref{bud:cor}.} (a) is part (c) of the theorem with $s(P)=0$; a vacancy has $\beta=\kappa(A)$, and $\kappa(A)\ge1$ because the $c(A)$ contacts of a locally jammed set $A$ need a positive linear dependency on its $d|A|$ velocities. (b) Without contacts between different replacements $\kappa$ is additive, so the theorem applies to the union of the replaced sets, and $s(P)=N(\bar Z-2d)/2-d(d-1)/2$. \qed

\emph{Fixed cell.} Without the strain there are $d(N'-1)$ degrees of freedom, and collective jamming of $P'$ at fixed cell needs $M'-d(N'-1)=d(d+1)/2+s(P)-\beta\ge1$ by Theorem~\ref{bud:thm}(a). A packing that is isostatic for strict jamming thus has $d(d+1)/2-1$ spare contacts against collective jamming, $5$ in space and $2$ in the plane. The budgets of our defects exceed them, so that for these defects the conclusion does not depend on the choice between strict and collective jamming.

\emph{Limits.} Counting does not exclude replacements with $\beta=0$, also in an isostatic packing. Whether a replacement with $\beta=0$ exists in an isostatic packing of identical spheres is open. In $45$ numerically generated isostatic packings of $16$ to $512$ spheres (for $25$ of them the backbone without its rattlers), none of the $8.4\times10^5$ positions at which a further sphere would touch three spheres has a fourth contact (nearest miss $2\times10^{-10}$, with contacts met to $10^{-14}$), and every replacement that inserts two such spheres at unit distance within $10^{-9}$ has $\beta\ge4$. Rattlers are excluded by (R); the theorem says nothing about packings in which only the backbone is jammed. Note also that ``isostatic'' depends on the cell: the fcc crystal is isostatic on its primitive cell and has three redundant contacts per sphere on large cells. The cell-independent statement is Eq.~\eqref{bud:eq:density}.

\section{Redundancy and hosts of the swaps}
\label{app:hosts}

\emph{Contacts and fluctuations.} Let the swap sites form a lattice such that fillings of different sites do not touch, as on the lattices of Secs.~\ref{sec:hcp} and \ref{sec:other}. Per site, let the packing with every site swapped have $N_s$ spheres and $M_s$ contacts, and let a dense filling add $\Delta N$ spheres and $\Delta M$ contacts, so that $\beta=\Delta M-d\,\Delta N$; see Table~\ref{bud:tab}. For independent swaps with probability $p$ there are $\bar N=N_s+(1-p)\Delta N$ spheres per site, and the mean contact number $\bar Z$ satisfies
\begin{equation}
\label{host:eq:count}
\tfrac12\bar N(\bar Z-2d)=r_s+(1-p)\beta,\qquad r_s=M_s-dN_s .
\end{equation}
The left-hand side is the number of redundant contacts per site, up to a constant per cell, and $r_s>0$ because the packing with every site swapped is strictly jammed. Theorem~\ref{thm:variance} reads $S(0)=(\Delta N)^2p(1-p)/\bar N$. Eliminating $1-p$,
\begin{equation}
\label{host:eq:pay}
S(0)=\frac{p\,(\Delta N)^2}{2\beta}\Big(\bar Z-2d-\frac{2r_s}{\bar N}\Big)<\frac{(\Delta N)^2}{2\beta}\,(\bar Z-2d).
\end{equation}
The fluctuations are paid for with redundant contacts: a dense filling holds $\beta$ more of them than a sparse one, and $S(0)$ measures the randomness of where they sit. The prefactor $(\Delta N)^2/2\beta$ is $2/21$, $1/3$ and $1/6$ for the hcp, fcc and planar swaps. Equation~\eqref{host:eq:pay} sets no threshold on $\bar Z$, and the examples cover a wide range; see Table~\ref{host:tab}.

\begin{table}[t]
\caption{Contact numbers of the swap lattices: $N_s$, $M_s$ and $r_s$ per swap site of the packing with every site swapped, the mean contact number $\bar Z$ from $p=0$ to $p=1$, and the largest $S(0)$ over $p$. The lattices are those of Secs.~\ref{sec:hcp} and \ref{sec:other}; fcc$_{24}$ is the certified fcc lattice with $24$ sites per swap site (see Appendix~\ref{app:fccx}). The counts agree with Table~\ref{bud:tab}.}
\label{host:tab}
\begin{ruledtabular}
\begin{tabular}{lccccc}
lattice & $N_s$ & $M_s$ & $r_s$ & $\bar Z$ & $\max S(0)$ \\
\hline
hcp & 34 & 189 & 87 & $12\to11.12$ & 0.029 \\
fcc & 90 & 504 & 234 & $12\to11.2$ & 0.097 \\
fcc$_{24}$ & 18 & 72 & 18 & $12\to8$ & 0.43 \\
plane & 16 & 36 & 4 & $4.82\to4.5$ & 0.015 \\
\end{tabular}
\end{ruledtabular}
\end{table}

In floating-point tests, some fcc swap lattices with $20$ sites per swap site, on which neighboring fillings touch, remain strictly jammed with every site swapped, with $\bar Z$ as low as $52/7\approx7.43$.

\emph{A cluster suffices.} Let $\clu$ be the $36$ spheres of three consecutive layers of hcp that lie within distance $\sqrt3$ of a swap site $\q$ of the middle layer, twelve in each layer. It contains the triangle $T$, the $21$ neighbors of $T$ and twelve further spheres, and $\clu'=(\clu\setminus T)\cup\{\q\}$. As a bar framework $\clu$ has $132$ contacts and rank $102=3\cdot36-6$, hence $30$ independent self-stresses; $\clu'$ has $105$ contacts and rank $96=3\cdot34-6$, hence $9$. The swap spends its budget $\beta=21$ inside the cluster.

\begin{theorem}[Swap in a general host]
\label{host:thm:cluster}
Let $P$ be a saturated packing with properties \textup{(F)} and \textup{(R)} that contains pairwise disjoint congruent copies $\clu_i$ of $\clu$. Suppose that for each $i$ there is $\omega_i>0$ such that the weights of \textup{(F)} lie between $\omega_i$ and $\tfrac75\omega_i$ on the $30$ contacts of $T_i$ with its neighbors and are at least $\omega_i$ on the $99$ contacts among the other $33$ spheres of $\clu_i$. Then the swap in any subset of the clusters gives a saturated packing with properties \textup{(F)} and \textup{(R)}.
\end{theorem}

As for the swap arrays of Sec.~\ref{sec:hcp}, it follows that no finite set of spheres of the swapped packing can be moved while the others are fixed. If $P$ and the set of swapped clusters are periodic, the swapped packing is strictly jammed for every cell, also against finite motions; if they are statistically homogeneous, it is translation-invariantly strictly jammed to first order. If the clusters have density $\rho_{\clu}>0$ and the swaps are independent with probability $p$, then $\sigma_N^2(R)\ge4p(1-p)\,\rho_{\clu}|B_{R-1}|$, whatever the fluctuations of $P$.

\emph{Proof.} Three exact computations on $\clu$ alone are used. (i) On a rational grid with covering radius below $0.07$ and the Lipschitz bound for the distance to the nearest center: every point within distance $1$ of $\q$ is closer than $1$ to a sphere of $\clu$; every point within $1$ of a sphere of $T$ is closer than $1$ to a sphere of $\clu'$; and every point at distance $1$ from a sphere $t$ of $T$ is closer than $1$ to a sphere of $\clu$ other than $t$. Centers of $P$ outside $\clu_i$ are at distance at least $1$ from all spheres of $\clu_i$. Hence none is within distance $1$ of $\q_i$, the inserted spheres are more than $1$ apart, each touches exactly its six neighbors in $\clu_i$, the spheres of $T_i$ have no contacts outside $\clu_i$, and the swapped packing is saturated. (ii) Scale $\omega_i=1$ and let $w$ be the weights on the $30$ contacts of $T_i$ with its neighbors. A certificate consisting of a rational vector $\chi_0$ and a rational $105\times30$ matrix $C$ defines $\chi=\chi_0+C(w-1)$ on the contacts of $\clu'$. For every $w$ that is force balanced at the three spheres of $T$, $\chi$ exerts on every sphere of $\clu'$ exactly the force that the removed contacts exerted, and for all $w\in[1,\tfrac75]^{30}$ the new weights, $\chi$ on the six contacts of $\q$ and $\omega+\chi$ on the $99$ others, exceed $0.105$. The virial identity of Appendix~\ref{app:hcp} gives $\sum\chi_{\x\y}(\y-\x)\otimes(\y-\x)$ equal to the same sum over the removed contacts, so the mean stress does not change. This is (F). (iii) A bar flex of the swapped packing is a rigid-body motion on each $\clu_i'$. Extended by that motion to $T_i$ it is a bar flex of $P$, hence one rigid-body motion by (R). \qed

The matrix $C$ was found by a linear program that maximizes the smallest new weight over all admissible $w$; this method works up to a ratio of about $1.447$ between the largest and the smallest weight. We have not constructed the analogous clusters for the fcc and planar swaps.

\emph{Disordered packings.} Beyond its cluster the swap needs no crystalline order. The cluster itself is a strong requirement. A self-stress of $\clu_i$, extended by zero, is a self-stress of $P$ with zero virial. A periodic strictly jammed packing with $k$ clusters per cell that are disjoint modulo the periods therefore has $s\ge30k$ redundant contacts,
\begin{equation}
\frac kN<\frac{\bar Z-6}{60},
\end{equation}
and a packing that is isostatic on such a cell contains none. Our ensembles all have Bragg peaks: the fillings are assigned at random to a periodic backbone, so the mean density of centers, given the position of the backbone, is periodic. A host without Bragg peaks would have to be an aperiodic strictly jammed saturated packing that contains the clusters at positive density with contact forces as in Theorem~\ref{host:thm:cluster}, for instance a jammed polycrystal of randomly oriented grains. We know of no proof or numerical example of such a packing, so whether swaps occur in strictly jammed saturated packings without Bragg peaks is open.

\section{Number variance}
\label{app:variance}

\emph{Proof of Theorem~\ref{thm:variance}.} Let $\Lambda$ be the lattice of swap sites, first assumed to be a lattice of periods of the crystal, $U$ the uniform shift in a cell of $\Lambda$ and $\nu$ the signed measure that counts the spheres of the dense filling minus those of the sparse filling at one site, $\nu(\R^d)=\Delta N$. Conditionally on $U$ the states are independent, so $\Var(N(B_R)\,|\,U)=p(1-p)\sum_{k\in\Lambda}\nu(B_R-U-k)^2$. The summand is $(\Delta N)^2$ for sites whose fillings lie inside the ball, zero for those outside, and bounded for the $O(R^{d-1})$ sites near the boundary, which gives the leading term of Eq.~\eqref{eq:variance} uniformly in $U$. The conditional mean $\E[N(B_R)\,|\,U]$ is the number of points of a periodic weighted pattern in a randomly shifted ball. By Parseval's identity its variance is $V_c^{-2}\sum_{\mathbf k\ne0}|m(\mathbf k)|^2|\widehat{\mathbf 1}_{B_R}(\mathbf k)|^2$ over the dual lattice, with bounded $m$, and $|\widehat{\mathbf 1}_{B_R}(\mathbf k)|^2\le CR^{d-1}|\mathbf k|^{-d-1}$ is summable, which gives $O(R^{d-1})$. The law of total variance completes the proof. Ergodicity holds because the states are independent and the shift is uniform. For almost every realization the spatial variance equals $\sigma_N^2(R)$ for all rational $R$, and for all $R$ by monotonicity of $N(B_R)$ in $R$ and continuity of its second moment. If $\Lambda$ is not a lattice of periods of the crystal, as for a lattice of hcp swap sites in both layer types, the fillings at different sites differ by a symmetry of the crystal. Then $\nu$ depends on the site through finitely many measures of the same total mass $\Delta N$ (for hcp, $\nu$ and its point reflection in the layers of the other type), $U$ is uniform in a cell of a lattice of common periods of the crystal and of $\Lambda$ (for hcp, the vectors of $\Lambda$ that connect layers of the same type, a sublattice of index two), and the proof is unchanged. \qed

\emph{General defect processes.} For a set $Q$ of swapped sites, $N_X(W)=N_H(W)-\sum_{\q\in Q}\nu(W-\q)$, where $N_H$ counts the host, the crystal without swaps, of density $\rho_H$. If the distribution of $Q$ is invariant under the lattice translations, with summable covariances, the boundary terms have variance $O(R^{d-1})$, and so does $N_H$ under the uniform shift. By the Cauchy--Schwarz inequality $\Var N_X(B_R)=(\Delta N)^2\Var N_Q(B_R)+O(R^{d-1/2})$, hence $S(0)=(\Delta N)^2\rho_QS_Q(0)/\rho$ with $\rho=\rho_H-\rho_Q\Delta N$.

\emph{Number variance and structure factor.} For a statistically homogeneous packing, $\sigma_N^2(R)/(\rho|B_R|)$ is the integral of the structure factor against the kernel $|\widehat{\mathbf 1}_{B_R}(\mathbf k)|^2/[(2\pi)^d|B_R|]$, which has unit mass, concentrates at the origin as $R\to\infty$ and is at most $CR^{-1}|\mathbf k|^{-d-1}$. The structure factor, taken without the forward-scattering peak at the origin, is a translation-bounded measure, so its part away from the origin, Bragg peaks included, contributes $O(R^{-1})$, a surface term in the variance; if the packing is ergodic and the structure factor has, near the origin, a density that is continuous there, the limit is the value $S(0)$ of this density at the origin~\cite{Torquato2018}. For independent swaps on any lattice of sites, the computation below gives the diffuse structure factor $p(1-p)|\hat\nu(\mathbf k)|^2/(\rho V_c)$, to which Bragg peaks at the nonzero reciprocal vectors of that lattice are added; here $\hat\nu$ is the Fourier transform of the measure $\nu$ above and $\hat\nu(0)=\Delta N$, so that $k\to0$ recovers Theorem~\ref{thm:variance}.

\emph{Structure factor of the hcp swap arrays.} In a periodic box with $N$ spheres, $S(\mathbf k)=|\sum_j e^{-i\mathbf k\cdot\x_j}|^2/N$ at the wave vectors $\mathbf k\ne0$ of the box. If $\mathbf k$ is not a reciprocal vector of hcp, the sum over the perfect crystal vanishes, and a swap at $\q$ contributes $e^{-i\mathbf k\cdot\q}g(\mathbf k)$ with $g(\mathbf k)=1-\sum_{j=1}^3e^{-i\mathbf k\cdot\mathbf d_j}$, where the $\mathbf d_j$ point from the swap site to the three removed spheres, $|\mathbf d_j|=1/\sqrt3$ (in odd layers the $\mathbf d_j$ are reversed). For independent swaps on the lattice of Sec.~\ref{sec:sharp}, with $36-2p$ spheres per cell on average, this gives away from the reciprocal vectors of that lattice
\begin{equation}
\label{eq:diffuse}
S(\mathbf k)=\frac{p(1-p)\,|g(\mathbf k)|^2}{36-2p}
\end{equation}
in expectation, up to the relative fluctuation of $N$. The average of $|g(\mathbf k)|^2$ over directions is $4-6\,\mathrm{sinc}(k/\sqrt3)+6\,\mathrm{sinc}(k)$ with $\mathrm{sinc}\,x=\sin x/x$, and $k\to0$ recovers $S(0)$ of Sec.~\ref{sec:sharp}. Figure~\ref{fig:sk} evaluates the sums over the swaps by fast Fourier transforms, which agrees with the direct sum over all spheres to a relative $10^{-12}$, and averages over $64$ realizations of the independent swaps and $32$ of the random sequential swaps.

\section{Numerical checks}
\label{app:numerics}

\emph{Protocol.} For a periodic cell with $N$ spheres we list the contacts (tolerance $10^{-9}$), form the rigidity matrix with the $d(d+1)/2$ symmetric strain components, and test first-order strict jamming in two equivalent ways: (i) by a linear program as in Refs.~\cite{DonevJAP2004,DonevJCP2004}, maximizing $\sum f-\tr G$ over the admissible cone, with optimum zero for a jammed packing; (ii) by the dual certificate of Sec.~\ref{sec:mechanism}, a linear program for the force-balanced isotropic stress with the largest smallest weight, together with the nullity of the rigidity matrix, which must equal $d$. Holes are computed from the Voronoi vertices. These computations are floating point; the statements labeled exact in the text were verified in rational arithmetic or over $\mathbb{Q}(\sqrt{33})$.

\emph{Hexagonal close-packed.} A single swap is strictly jammed in all cells tested, from $62$ to $1726$ spheres. Controls behave as expected: the simple cubic packing is flagged, and so is a swap with two or three of the upper contacts of the inserted sphere removed. Random swap arrays in both layer types with minimal distance $\sqrt{14/3}$ pass at up to $14\%$ removed sites, with the superposed stress of Appendix~\ref{app:hcp} exactly force balanced. The triple of Fig.~\ref{fig:sharp} fails, and a finite unjamming motion was computed for it. Triangular swaps with $k=3,4$ pass in cells of about $1440$ spheres.

\emph{Face-centered cubic.} The fcc swap passes in the single cell for both fillings and in four mixed supercells of up to $372$ spheres, with largest squared hole radius $0.8200$.

\emph{Disks in the plane.} The planar swap passes for all assignments on $1\times2$, $2\times1$, $2\times2$ and $3\times2$ cells and for six random assignments on $3\times3$ and $4\times4$ cells, with largest squared hole radius $0.7080$; a scan of the Brillouin zone finds no rank loss of the Bloch rigidity matrix away from zero phase.


\begin{thebibliography}{53}%
\makeatletter
\providecommand \@ifxundefined [1]{%
 \@ifx{#1\undefined}
}%
\providecommand \@ifnum [1]{%
 \ifnum #1\expandafter \@firstoftwo
 \else \expandafter \@secondoftwo
 \fi
}%
\providecommand \@ifx [1]{%
 \ifx #1\expandafter \@firstoftwo
 \else \expandafter \@secondoftwo
 \fi
}%
\providecommand \natexlab [1]{#1}%
\providecommand \enquote  [1]{``#1''}%
\providecommand \bibnamefont  [1]{#1}%
\providecommand \bibfnamefont [1]{#1}%
\providecommand \citenamefont [1]{#1}%
\providecommand \href@noop [0]{\@secondoftwo}%
\providecommand \href [0]{\begingroup \@sanitize@url \@href}%
\providecommand \@href[1]{\@@startlink{#1}\@@href}%
\providecommand \@@href[1]{\endgroup#1\@@endlink}%
\providecommand \@sanitize@url [0]{\catcode `\\12\catcode `\$12\catcode
  `\&12\catcode `\#12\catcode `\^12\catcode `\_12\catcode `\%12\relax}%
\providecommand \@@startlink[1]{}%
\providecommand \@@endlink[0]{}%
\providecommand \url  [0]{\begingroup\@sanitize@url \@url }%
\providecommand \@url [1]{\endgroup\@href {#1}{\urlprefix }}%
\providecommand \urlprefix  [0]{URL }%
\providecommand \Eprint [0]{\href }%
\providecommand \doibase [0]{https://doi.org/}%
\providecommand \selectlanguage [0]{\@gobble}%
\providecommand \bibinfo  [0]{\@secondoftwo}%
\providecommand \bibfield  [0]{\@secondoftwo}%
\providecommand \translation [1]{[#1]}%
\providecommand \BibitemOpen [0]{}%
\providecommand \bibitemStop [0]{}%
\providecommand \bibitemNoStop [0]{.\EOS\space}%
\providecommand \EOS [0]{\spacefactor3000\relax}%
\providecommand \BibitemShut  [1]{\csname bibitem#1\endcsname}%
\let\auto@bib@innerbib\@empty
\bibitem [{\citenamefont {Torquato}\ and\ \citenamefont
  {Stillinger}(2003)}]{TorquatoStillinger2003}%
  \BibitemOpen
  \bibfield  {author} {\bibinfo {author} {\bibfnamefont {S.}~\bibnamefont
  {Torquato}}\ and\ \bibinfo {author} {\bibfnamefont {F.~H.}\ \bibnamefont
  {Stillinger}},\ }\bibfield  {title} {\bibinfo {title} {Local density
  fluctuations, hyperuniformity, and order metrics},\ }\href
  {https://doi.org/10.1103/PhysRevE.68.041113} {\bibfield  {journal} {\bibinfo
  {journal} {Phys. Rev. E}\ }\textbf {\bibinfo {volume} {68}},\ \bibinfo
  {pages} {041113} (\bibinfo {year} {2003})}\BibitemShut {NoStop}%
\bibitem [{\citenamefont {Torquato}(2018)}]{Torquato2018}%
  \BibitemOpen
  \bibfield  {author} {\bibinfo {author} {\bibfnamefont {S.}~\bibnamefont
  {Torquato}},\ }\bibfield  {title} {\bibinfo {title} {Hyperuniform states of
  matter},\ }\href {https://doi.org/10.1016/j.physrep.2018.03.001} {\bibfield
  {journal} {\bibinfo  {journal} {Phys. Rep.}\ }\textbf {\bibinfo {volume}
  {745}},\ \bibinfo {pages} {1} (\bibinfo {year} {2018})}\BibitemShut {NoStop}%
\bibitem [{\citenamefont {Torquato}(2026)}]{Torquato2026}%
  \BibitemOpen
  \bibfield  {author} {\bibinfo {author} {\bibfnamefont {S.}~\bibnamefont
  {Torquato}},\ }\bibfield  {title} {\bibinfo {title} {Physics of sphere
  packings},\ }\href {https://doi.org/10.1038/s42254-026-00925-w} {\bibfield
  {journal} {\bibinfo  {journal} {Nat. Rev. Phys.}\ }\textbf {\bibinfo {volume}
  {8}},\ \bibinfo {pages} {261} (\bibinfo {year} {2026})}\BibitemShut {NoStop}%
\bibitem [{\citenamefont {Torquato}\ and\ \citenamefont
  {Stillinger}(2001)}]{TorquatoStillinger2001}%
  \BibitemOpen
  \bibfield  {author} {\bibinfo {author} {\bibfnamefont {S.}~\bibnamefont
  {Torquato}}\ and\ \bibinfo {author} {\bibfnamefont {F.~H.}\ \bibnamefont
  {Stillinger}},\ }\bibfield  {title} {\bibinfo {title} {Multiplicity of
  generation, selection, and classification procedures for jammed hard-particle
  packings},\ }\href {https://doi.org/10.1021/jp011960q} {\bibfield  {journal}
  {\bibinfo  {journal} {J. Phys. Chem. B}\ }\textbf {\bibinfo {volume} {105}},\
  \bibinfo {pages} {11849} (\bibinfo {year} {2001})}\BibitemShut {NoStop}%
\bibitem [{\citenamefont {Donev}\ \emph
  {et~al.}(2004{\natexlab{a}})\citenamefont {Donev}, \citenamefont {Torquato},
  \citenamefont {Stillinger},\ and\ \citenamefont {Connelly}}]{DonevJAP2004}%
  \BibitemOpen
  \bibfield  {author} {\bibinfo {author} {\bibfnamefont {A.}~\bibnamefont
  {Donev}}, \bibinfo {author} {\bibfnamefont {S.}~\bibnamefont {Torquato}},
  \bibinfo {author} {\bibfnamefont {F.~H.}\ \bibnamefont {Stillinger}},\ and\
  \bibinfo {author} {\bibfnamefont {R.}~\bibnamefont {Connelly}},\ }\bibfield
  {title} {\bibinfo {title} {Jamming in hard sphere and disk packings},\ }\href
  {https://doi.org/10.1063/1.1633647} {\bibfield  {journal} {\bibinfo
  {journal} {J. Appl. Phys.}\ }\textbf {\bibinfo {volume} {95}},\ \bibinfo
  {pages} {989} (\bibinfo {year} {2004}{\natexlab{a}})}\BibitemShut {NoStop}%
\bibitem [{\citenamefont {Stillinger}\ \emph {et~al.}(2003)\citenamefont
  {Stillinger}, \citenamefont {Sakai},\ and\ \citenamefont
  {Torquato}}]{StillingerSakaiTorquato2003}%
  \BibitemOpen
  \bibfield  {author} {\bibinfo {author} {\bibfnamefont {F.~H.}\ \bibnamefont
  {Stillinger}}, \bibinfo {author} {\bibfnamefont {H.}~\bibnamefont {Sakai}},\
  and\ \bibinfo {author} {\bibfnamefont {S.}~\bibnamefont {Torquato}},\
  }\bibfield  {title} {\bibinfo {title} {Lattice-based random jammed
  configurations for hard particles},\ }\href
  {https://doi.org/10.1103/PhysRevE.67.031107} {\bibfield  {journal} {\bibinfo
  {journal} {Phys. Rev. E}\ }\textbf {\bibinfo {volume} {67}},\ \bibinfo
  {pages} {031107} (\bibinfo {year} {2003})}\BibitemShut {NoStop}%
\bibitem [{\citenamefont {Kim}\ and\ \citenamefont
  {Torquato}(2018)}]{KimTorquato2018}%
  \BibitemOpen
  \bibfield  {author} {\bibinfo {author} {\bibfnamefont {J.}~\bibnamefont
  {Kim}}\ and\ \bibinfo {author} {\bibfnamefont {S.}~\bibnamefont {Torquato}},\
  }\bibfield  {title} {\bibinfo {title} {Effect of imperfections on the
  hyperuniformity of many-body systems},\ }\href
  {https://doi.org/10.1103/PhysRevB.97.054105} {\bibfield  {journal} {\bibinfo
  {journal} {Phys. Rev. B}\ }\textbf {\bibinfo {volume} {97}},\ \bibinfo
  {pages} {054105} (\bibinfo {year} {2018})}\BibitemShut {NoStop}%
\bibitem [{\citenamefont {Torquato}\ \emph {et~al.}(2006)\citenamefont
  {Torquato}, \citenamefont {Uche},\ and\ \citenamefont
  {Stillinger}}]{TorquatoUcheStillinger2006}%
  \BibitemOpen
  \bibfield  {author} {\bibinfo {author} {\bibfnamefont {S.}~\bibnamefont
  {Torquato}}, \bibinfo {author} {\bibfnamefont {O.~U.}\ \bibnamefont {Uche}},\
  and\ \bibinfo {author} {\bibfnamefont {F.~H.}\ \bibnamefont {Stillinger}},\
  }\bibfield  {title} {\bibinfo {title} {Random sequential addition of hard
  spheres in high {E}uclidean dimensions},\ }\href
  {https://doi.org/10.1103/PhysRevE.74.061308} {\bibfield  {journal} {\bibinfo
  {journal} {Phys. Rev. E}\ }\textbf {\bibinfo {volume} {74}},\ \bibinfo
  {pages} {061308} (\bibinfo {year} {2006})}\BibitemShut {NoStop}%
\bibitem [{\citenamefont {Zhang}\ and\ \citenamefont
  {Torquato}(2013)}]{ZhangTorquato2013}%
  \BibitemOpen
  \bibfield  {author} {\bibinfo {author} {\bibfnamefont {G.}~\bibnamefont
  {Zhang}}\ and\ \bibinfo {author} {\bibfnamefont {S.}~\bibnamefont
  {Torquato}},\ }\bibfield  {title} {\bibinfo {title} {Precise algorithm to
  generate random sequential addition of hard hyperspheres at saturation},\
  }\href {https://doi.org/10.1103/PhysRevE.88.053312} {\bibfield  {journal}
  {\bibinfo  {journal} {Phys. Rev. E}\ }\textbf {\bibinfo {volume} {88}},\
  \bibinfo {pages} {053312} (\bibinfo {year} {2013})}\BibitemShut {NoStop}%
\bibitem [{\citenamefont {Torquato}\ \emph {et~al.}(2000)\citenamefont
  {Torquato}, \citenamefont {Truskett},\ and\ \citenamefont
  {Debenedetti}}]{TorquatoTruskettDebenedetti2000}%
  \BibitemOpen
  \bibfield  {author} {\bibinfo {author} {\bibfnamefont {S.}~\bibnamefont
  {Torquato}}, \bibinfo {author} {\bibfnamefont {T.~M.}\ \bibnamefont
  {Truskett}},\ and\ \bibinfo {author} {\bibfnamefont {P.~G.}\ \bibnamefont
  {Debenedetti}},\ }\bibfield  {title} {\bibinfo {title} {Is random close
  packing of spheres well defined?},\ }\href
  {https://doi.org/10.1103/PhysRevLett.84.2064} {\bibfield  {journal} {\bibinfo
   {journal} {Phys. Rev. Lett.}\ }\textbf {\bibinfo {volume} {84}},\ \bibinfo
  {pages} {2064} (\bibinfo {year} {2000})}\BibitemShut {NoStop}%
\bibitem [{\citenamefont {Donev}\ \emph
  {et~al.}(2005{\natexlab{a}})\citenamefont {Donev}, \citenamefont
  {Stillinger},\ and\ \citenamefont {Torquato}}]{Donev2005}%
  \BibitemOpen
  \bibfield  {author} {\bibinfo {author} {\bibfnamefont {A.}~\bibnamefont
  {Donev}}, \bibinfo {author} {\bibfnamefont {F.~H.}\ \bibnamefont
  {Stillinger}},\ and\ \bibinfo {author} {\bibfnamefont {S.}~\bibnamefont
  {Torquato}},\ }\bibfield  {title} {\bibinfo {title} {Unexpected density
  fluctuations in jammed disordered sphere packings},\ }\href
  {https://doi.org/10.1103/PhysRevLett.95.090604} {\bibfield  {journal}
  {\bibinfo  {journal} {Phys. Rev. Lett.}\ }\textbf {\bibinfo {volume} {95}},\
  \bibinfo {pages} {090604} (\bibinfo {year} {2005}{\natexlab{a}})}\BibitemShut
  {NoStop}%
\bibitem [{\citenamefont {Atkinson}\ \emph {et~al.}(2016)\citenamefont
  {Atkinson}, \citenamefont {Zhang}, \citenamefont {Hopkins},\ and\
  \citenamefont {Torquato}}]{Atkinson2016}%
  \BibitemOpen
  \bibfield  {author} {\bibinfo {author} {\bibfnamefont {S.}~\bibnamefont
  {Atkinson}}, \bibinfo {author} {\bibfnamefont {G.}~\bibnamefont {Zhang}},
  \bibinfo {author} {\bibfnamefont {A.~B.}\ \bibnamefont {Hopkins}},\ and\
  \bibinfo {author} {\bibfnamefont {S.}~\bibnamefont {Torquato}},\ }\bibfield
  {title} {\bibinfo {title} {Critical slowing down and hyperuniformity on
  approach to jamming},\ }\href {https://doi.org/10.1103/PhysRevE.94.012902}
  {\bibfield  {journal} {\bibinfo  {journal} {Phys. Rev. E}\ }\textbf {\bibinfo
  {volume} {94}},\ \bibinfo {pages} {012902} (\bibinfo {year}
  {2016})}\BibitemShut {NoStop}%
\bibitem [{\citenamefont {Maher}\ \emph {et~al.}(2023)\citenamefont {Maher},
  \citenamefont {Jiao},\ and\ \citenamefont {Torquato}}]{Maher2023}%
  \BibitemOpen
  \bibfield  {author} {\bibinfo {author} {\bibfnamefont {C.~E.}\ \bibnamefont
  {Maher}}, \bibinfo {author} {\bibfnamefont {Y.}~\bibnamefont {Jiao}},\ and\
  \bibinfo {author} {\bibfnamefont {S.}~\bibnamefont {Torquato}},\ }\bibfield
  {title} {\bibinfo {title} {Hyperuniformity of maximally random jammed
  packings of hyperspheres across spatial dimensions},\ }\href
  {https://doi.org/10.1103/PhysRevE.108.064602} {\bibfield  {journal} {\bibinfo
   {journal} {Phys. Rev. E}\ }\textbf {\bibinfo {volume} {108}},\ \bibinfo
  {pages} {064602} (\bibinfo {year} {2023})}\BibitemShut {NoStop}%
\bibitem [{\citenamefont {Wilken}\ \emph {et~al.}(2021)\citenamefont {Wilken},
  \citenamefont {Guerra}, \citenamefont {Levine},\ and\ \citenamefont
  {Chaikin}}]{Wilken2021}%
  \BibitemOpen
  \bibfield  {author} {\bibinfo {author} {\bibfnamefont {S.}~\bibnamefont
  {Wilken}}, \bibinfo {author} {\bibfnamefont {R.~E.}\ \bibnamefont {Guerra}},
  \bibinfo {author} {\bibfnamefont {D.}~\bibnamefont {Levine}},\ and\ \bibinfo
  {author} {\bibfnamefont {P.~M.}\ \bibnamefont {Chaikin}},\ }\bibfield
  {title} {\bibinfo {title} {Random close packing as a dynamical phase
  transition},\ }\href {https://doi.org/10.1103/PhysRevLett.127.038002}
  {\bibfield  {journal} {\bibinfo  {journal} {Phys. Rev. Lett.}\ }\textbf
  {\bibinfo {volume} {127}},\ \bibinfo {pages} {038002} (\bibinfo {year}
  {2021})}\BibitemShut {NoStop}%
\bibitem [{\citenamefont {Rissone}\ \emph {et~al.}(2021)\citenamefont
  {Rissone}, \citenamefont {Corwin},\ and\ \citenamefont
  {Parisi}}]{RissoneCorwinParisi2021}%
  \BibitemOpen
  \bibfield  {author} {\bibinfo {author} {\bibfnamefont {P.}~\bibnamefont
  {Rissone}}, \bibinfo {author} {\bibfnamefont {E.~I.}\ \bibnamefont
  {Corwin}},\ and\ \bibinfo {author} {\bibfnamefont {G.}~\bibnamefont
  {Parisi}},\ }\bibfield  {title} {\bibinfo {title} {Long-range anomalous decay
  of the correlation in jammed packings},\ }\href
  {https://doi.org/10.1103/PhysRevLett.127.038001} {\bibfield  {journal}
  {\bibinfo  {journal} {Phys. Rev. Lett.}\ }\textbf {\bibinfo {volume} {127}},\
  \bibinfo {pages} {038001} (\bibinfo {year} {2021})}\BibitemShut {NoStop}%
\bibitem [{\citenamefont {Torquato}(2021)}]{Torquato2021}%
  \BibitemOpen
  \bibfield  {author} {\bibinfo {author} {\bibfnamefont {S.}~\bibnamefont
  {Torquato}},\ }\bibfield  {title} {\bibinfo {title} {Structural
  characterization of many-particle systems on approach to hyperuniform
  states},\ }\href {https://doi.org/10.1103/PhysRevE.103.052126} {\bibfield
  {journal} {\bibinfo  {journal} {Phys. Rev. E}\ }\textbf {\bibinfo {volume}
  {103}},\ \bibinfo {pages} {052126} (\bibinfo {year} {2021})}\BibitemShut
  {NoStop}%
\bibitem [{\citenamefont {Moukarzel}(1998)}]{Moukarzel1998}%
  \BibitemOpen
  \bibfield  {author} {\bibinfo {author} {\bibfnamefont {C.~F.}\ \bibnamefont
  {Moukarzel}},\ }\bibfield  {title} {\bibinfo {title} {Isostatic phase
  transition and instability in stiff granular materials},\ }\href
  {https://doi.org/10.1103/PhysRevLett.81.1634} {\bibfield  {journal} {\bibinfo
   {journal} {Phys. Rev. Lett.}\ }\textbf {\bibinfo {volume} {81}},\ \bibinfo
  {pages} {1634} (\bibinfo {year} {1998})}\BibitemShut {NoStop}%
\bibitem [{\citenamefont {Tkachenko}\ and\ \citenamefont
  {Witten}(1999)}]{TkachenkoWitten1999}%
  \BibitemOpen
  \bibfield  {author} {\bibinfo {author} {\bibfnamefont {A.~V.}\ \bibnamefont
  {Tkachenko}}\ and\ \bibinfo {author} {\bibfnamefont {T.~A.}\ \bibnamefont
  {Witten}},\ }\bibfield  {title} {\bibinfo {title} {Stress propagation through
  frictionless granular material},\ }\href
  {https://doi.org/10.1103/PhysRevE.60.687} {\bibfield  {journal} {\bibinfo
  {journal} {Phys. Rev. E}\ }\textbf {\bibinfo {volume} {60}},\ \bibinfo
  {pages} {687} (\bibinfo {year} {1999})}\BibitemShut {NoStop}%
\bibitem [{\citenamefont {Roux}(2000)}]{Roux2000}%
  \BibitemOpen
  \bibfield  {author} {\bibinfo {author} {\bibfnamefont {J.-N.}\ \bibnamefont
  {Roux}},\ }\bibfield  {title} {\bibinfo {title} {Geometric origin of
  mechanical properties of granular materials},\ }\href
  {https://doi.org/10.1103/PhysRevE.61.6802} {\bibfield  {journal} {\bibinfo
  {journal} {Phys. Rev. E}\ }\textbf {\bibinfo {volume} {61}},\ \bibinfo
  {pages} {6802} (\bibinfo {year} {2000})}\BibitemShut {NoStop}%
\bibitem [{\citenamefont {Donev}\ \emph
  {et~al.}(2005{\natexlab{b}})\citenamefont {Donev}, \citenamefont {Torquato},\
  and\ \citenamefont {Stillinger}}]{DonevTorquatoStillinger2005PRE}%
  \BibitemOpen
  \bibfield  {author} {\bibinfo {author} {\bibfnamefont {A.}~\bibnamefont
  {Donev}}, \bibinfo {author} {\bibfnamefont {S.}~\bibnamefont {Torquato}},\
  and\ \bibinfo {author} {\bibfnamefont {F.~H.}\ \bibnamefont {Stillinger}},\
  }\bibfield  {title} {\bibinfo {title} {Pair correlation function
  characteristics of nearly jammed disordered and ordered hard-sphere
  packings},\ }\href {https://doi.org/10.1103/PhysRevE.71.011105} {\bibfield
  {journal} {\bibinfo  {journal} {Phys. Rev. E}\ }\textbf {\bibinfo {volume}
  {71}},\ \bibinfo {pages} {011105} (\bibinfo {year}
  {2005}{\natexlab{b}})}\BibitemShut {NoStop}%
\bibitem [{\citenamefont {Conway}\ and\ \citenamefont
  {Sloane}(1999)}]{ConwaySloane1999}%
  \BibitemOpen
  \bibfield  {author} {\bibinfo {author} {\bibfnamefont {J.~H.}\ \bibnamefont
  {Conway}}\ and\ \bibinfo {author} {\bibfnamefont {N.~J.~A.}\ \bibnamefont
  {Sloane}},\ }\href {https://doi.org/10.1007/978-1-4757-6568-7} {\emph
  {\bibinfo {title} {Sphere Packings, Lattices and Groups}}},\ \bibinfo
  {edition} {3rd}\ ed.\ (\bibinfo  {publisher} {Springer},\ \bibinfo {address}
  {New York},\ \bibinfo {year} {1999})\BibitemShut {NoStop}%
\bibitem [{\citenamefont {Zong}(1999)}]{Zong1999}%
  \BibitemOpen
  \bibfield  {author} {\bibinfo {author} {\bibfnamefont {C.}~\bibnamefont
  {Zong}},\ }\href {https://doi.org/10.1007/b98975} {\emph {\bibinfo {title}
  {Sphere Packings}}}\ (\bibinfo  {publisher} {Springer},\ \bibinfo {address}
  {New York},\ \bibinfo {year} {1999})\BibitemShut {NoStop}%
\bibitem [{\citenamefont {Torquato}(2002)}]{Torquato2002}%
  \BibitemOpen
  \bibfield  {author} {\bibinfo {author} {\bibfnamefont {S.}~\bibnamefont
  {Torquato}},\ }\href {https://doi.org/10.1007/978-1-4757-6355-3} {\emph
  {\bibinfo {title} {Random Heterogeneous Materials: Microstructure and
  Macroscopic Properties}}}\ (\bibinfo  {publisher} {Springer},\ \bibinfo
  {address} {New York},\ \bibinfo {year} {2002})\BibitemShut {NoStop}%
\bibitem [{\citenamefont {Torquato}\ and\ \citenamefont
  {Stillinger}(2010)}]{TorquatoStillinger2010}%
  \BibitemOpen
  \bibfield  {author} {\bibinfo {author} {\bibfnamefont {S.}~\bibnamefont
  {Torquato}}\ and\ \bibinfo {author} {\bibfnamefont {F.~H.}\ \bibnamefont
  {Stillinger}},\ }\bibfield  {title} {\bibinfo {title} {Jammed hard-particle
  packings: From {K}epler to {B}ernal and beyond},\ }\href
  {https://doi.org/10.1103/RevModPhys.82.2633} {\bibfield  {journal} {\bibinfo
  {journal} {Rev. Mod. Phys.}\ }\textbf {\bibinfo {volume} {82}},\ \bibinfo
  {pages} {2633} (\bibinfo {year} {2010})}\BibitemShut {NoStop}%
\bibitem [{\citenamefont {Lachi{\`e}ze-Rey}(2025)}]{LachiezeRey2025}%
  \BibitemOpen
  \bibfield  {author} {\bibinfo {author} {\bibfnamefont {R.}~\bibnamefont
  {Lachi{\`e}ze-Rey}},\ }\href@noop {} {\bibinfo {title} {Hyperuniform random
  measures, transport and rigidity}} (\bibinfo {year} {2025}),\ \Eprint
  {https://arxiv.org/abs/2510.18392} {arXiv:2510.18392} \BibitemShut {NoStop}%
\bibitem [{\citenamefont {Baake}\ and\ \citenamefont
  {Grimm}(2013)}]{BaakeGrimm2013}%
  \BibitemOpen
  \bibfield  {author} {\bibinfo {author} {\bibfnamefont {M.}~\bibnamefont
  {Baake}}\ and\ \bibinfo {author} {\bibfnamefont {U.}~\bibnamefont {Grimm}},\
  }\href {https://doi.org/10.1017/CBO9781139025256} {\emph {\bibinfo {title}
  {Aperiodic Order. Volume 1: A Mathematical Invitation}}}\ (\bibinfo
  {publisher} {Cambridge University Press},\ \bibinfo {address} {Cambridge},\
  \bibinfo {year} {2013})\BibitemShut {NoStop}%
\bibitem [{\citenamefont {Donev}\ \emph
  {et~al.}(2004{\natexlab{b}})\citenamefont {Donev}, \citenamefont {Torquato},
  \citenamefont {Stillinger},\ and\ \citenamefont {Connelly}}]{DonevJCP2004}%
  \BibitemOpen
  \bibfield  {author} {\bibinfo {author} {\bibfnamefont {A.}~\bibnamefont
  {Donev}}, \bibinfo {author} {\bibfnamefont {S.}~\bibnamefont {Torquato}},
  \bibinfo {author} {\bibfnamefont {F.~H.}\ \bibnamefont {Stillinger}},\ and\
  \bibinfo {author} {\bibfnamefont {R.}~\bibnamefont {Connelly}},\ }\bibfield
  {title} {\bibinfo {title} {A linear programming algorithm to test for jamming
  in hard-sphere packings},\ }\href {https://doi.org/10.1016/j.jcp.2003.11.022}
  {\bibfield  {journal} {\bibinfo  {journal} {J. Comput. Phys.}\ }\textbf
  {\bibinfo {volume} {197}},\ \bibinfo {pages} {139} (\bibinfo {year}
  {2004}{\natexlab{b}})}\BibitemShut {NoStop}%
\bibitem [{\citenamefont {Connelly}(2008)}]{Connelly2008}%
  \BibitemOpen
  \bibfield  {author} {\bibinfo {author} {\bibfnamefont {R.}~\bibnamefont
  {Connelly}},\ }\bibfield  {title} {\bibinfo {title} {Rigidity of packings},\
  }\href {https://doi.org/10.1016/j.ejc.2008.01.009} {\bibfield  {journal}
  {\bibinfo  {journal} {Eur. J. Combin.}\ }\textbf {\bibinfo {volume} {29}},\
  \bibinfo {pages} {1862} (\bibinfo {year} {2008})}\BibitemShut {NoStop}%
\bibitem [{\citenamefont {Connelly}\ \emph {et~al.}(2014)\citenamefont
  {Connelly}, \citenamefont {Shen},\ and\ \citenamefont
  {Smith}}]{ConnellyShenSmith2014}%
  \BibitemOpen
  \bibfield  {author} {\bibinfo {author} {\bibfnamefont {R.}~\bibnamefont
  {Connelly}}, \bibinfo {author} {\bibfnamefont {J.~D.}\ \bibnamefont {Shen}},\
  and\ \bibinfo {author} {\bibfnamefont {A.~D.}\ \bibnamefont {Smith}},\
  }\bibfield  {title} {\bibinfo {title} {Ball packings with periodic
  constraints},\ }\href {https://doi.org/10.1007/s00454-014-9636-z} {\bibfield
  {journal} {\bibinfo  {journal} {Discrete Comput. Geom.}\ }\textbf {\bibinfo
  {volume} {52}},\ \bibinfo {pages} {754} (\bibinfo {year} {2014})}\BibitemShut
  {NoStop}%
\bibitem [{\citenamefont {Kastis}\ and\ \citenamefont
  {Power}(2021)}]{KastisPower2021}%
  \BibitemOpen
  \bibfield  {author} {\bibinfo {author} {\bibfnamefont {E.}~\bibnamefont
  {Kastis}}\ and\ \bibinfo {author} {\bibfnamefont {S.~C.}\ \bibnamefont
  {Power}},\ }\bibfield  {title} {\bibinfo {title} {The first-order flexibility
  of a crystallographic framework},\ }\href
  {https://doi.org/10.1016/j.jmaa.2021.125404} {\bibfield  {journal} {\bibinfo
  {journal} {J. Math. Anal. Appl.}\ }\textbf {\bibinfo {volume} {504}},\
  \bibinfo {pages} {125404} (\bibinfo {year} {2021})}\BibitemShut {NoStop}%
\bibitem [{\citenamefont {Power}(2024)}]{Power2022}%
  \BibitemOpen
  \bibfield  {author} {\bibinfo {author} {\bibfnamefont {S.~C.}\ \bibnamefont
  {Power}},\ }\bibfield  {title} {\bibinfo {title} {Equilibrium stresses and
  rigidity for infinite tensegrities and frameworks},\ }\href
  {https://doi.org/10.1016/j.jmaa.2023.127655} {\bibfield  {journal} {\bibinfo
  {journal} {J. Math. Anal. Appl.}\ }\textbf {\bibinfo {volume} {529}},\
  \bibinfo {pages} {127655} (\bibinfo {year} {2024})}\BibitemShut {NoStop}%
\bibitem [{\citenamefont {Daley}\ and\ \citenamefont
  {Vere-Jones}(2008)}]{DaleyVereJones2008}%
  \BibitemOpen
  \bibfield  {author} {\bibinfo {author} {\bibfnamefont {D.~J.}\ \bibnamefont
  {Daley}}\ and\ \bibinfo {author} {\bibfnamefont {D.}~\bibnamefont
  {Vere-Jones}},\ }\href@noop {} {\emph {\bibinfo {title} {An Introduction to
  the Theory of Point Processes}}},\ \bibinfo {edition} {2nd}\ ed.,\
  Vol.~\bibinfo {volume} {II}\ (\bibinfo  {publisher} {Springer},\ \bibinfo
  {address} {New York},\ \bibinfo {year} {2008})\BibitemShut {NoStop}%
\bibitem [{\citenamefont {Korn}(1909)}]{Korn1909}%
  \BibitemOpen
  \bibfield  {author} {\bibinfo {author} {\bibfnamefont {A.}~\bibnamefont
  {Korn}},\ }\bibfield  {title} {\bibinfo {title} {{\"U}ber einige
  {U}ngleichungen, welche in der {T}heorie der elastischen und elektrischen
  {S}chwingungen eine {R}olle spielen},\ }\href@noop {} {\bibfield  {journal}
  {\bibinfo  {journal} {Bull. Int. Acad. Sci. Cracovie, Cl. Sci. Math. Nat.}\
  ,\ \bibinfo {pages} {705}} (\bibinfo {year} {1909})}\BibitemShut {NoStop}%
\bibitem [{\citenamefont {Horgan}(1995)}]{Horgan1995}%
  \BibitemOpen
  \bibfield  {author} {\bibinfo {author} {\bibfnamefont {C.~O.}\ \bibnamefont
  {Horgan}},\ }\bibfield  {title} {\bibinfo {title} {Korn's inequalities and
  their applications in continuum mechanics},\ }\href
  {https://doi.org/10.1137/1037123} {\bibfield  {journal} {\bibinfo  {journal}
  {SIAM Rev.}\ }\textbf {\bibinfo {volume} {37}},\ \bibinfo {pages} {491}
  (\bibinfo {year} {1995})}\BibitemShut {NoStop}%
\bibitem [{\citenamefont {Berezhnyy}\ and\ \citenamefont
  {Berlyand}(2006)}]{BerezhnyyBerlyand2006}%
  \BibitemOpen
  \bibfield  {author} {\bibinfo {author} {\bibfnamefont {M.}~\bibnamefont
  {Berezhnyy}}\ and\ \bibinfo {author} {\bibfnamefont {L.}~\bibnamefont
  {Berlyand}},\ }\bibfield  {title} {\bibinfo {title} {Continuum limit for
  three-dimensional mass-spring networks and discrete {K}orn's inequality},\
  }\href {https://doi.org/10.1016/j.jmps.2005.09.006} {\bibfield  {journal}
  {\bibinfo  {journal} {J. Mech. Phys. Solids}\ }\textbf {\bibinfo {volume}
  {54}},\ \bibinfo {pages} {635} (\bibinfo {year} {2006})}\BibitemShut
  {NoStop}%
\bibitem [{\citenamefont {Martinsson}\ and\ \citenamefont
  {Babu{\v{s}}ka}(2007)}]{MartinssonBabuska2007}%
  \BibitemOpen
  \bibfield  {author} {\bibinfo {author} {\bibfnamefont {P.~G.}\ \bibnamefont
  {Martinsson}}\ and\ \bibinfo {author} {\bibfnamefont {I.}~\bibnamefont
  {Babu{\v{s}}ka}},\ }\bibfield  {title} {\bibinfo {title} {Mechanics of
  materials with periodic truss or frame micro-structures},\ }\href
  {https://doi.org/10.1007/s00205-006-0044-2} {\bibfield  {journal} {\bibinfo
  {journal} {Arch. Ration. Mech. Anal.}\ }\textbf {\bibinfo {volume} {185}},\
  \bibinfo {pages} {201} (\bibinfo {year} {2007})}\BibitemShut {NoStop}%
\bibitem [{\citenamefont {Schmidt}\ and\ \citenamefont
  {Steinbach}(2025)}]{SchmidtSteinbach2022}%
  \BibitemOpen
  \bibfield  {author} {\bibinfo {author} {\bibfnamefont {B.}~\bibnamefont
  {Schmidt}}\ and\ \bibinfo {author} {\bibfnamefont {M.}~\bibnamefont
  {Steinbach}},\ }\bibfield  {title} {\bibinfo {title} {Korn type inequalities
  for objective structures},\ }\href
  {https://doi.org/10.1016/j.matpur.2025.103779} {\bibfield  {journal}
  {\bibinfo  {journal} {J. Math. Pures Appl.}\ }\textbf {\bibinfo {volume}
  {204}},\ \bibinfo {pages} {103779} (\bibinfo {year} {2025})}\BibitemShut
  {NoStop}%
\bibitem [{\citenamefont {Roth}\ and\ \citenamefont
  {Whiteley}(1981)}]{RothWhiteley1981}%
  \BibitemOpen
  \bibfield  {author} {\bibinfo {author} {\bibfnamefont {B.}~\bibnamefont
  {Roth}}\ and\ \bibinfo {author} {\bibfnamefont {W.}~\bibnamefont
  {Whiteley}},\ }\bibfield  {title} {\bibinfo {title} {Tensegrity frameworks},\
  }\href {https://doi.org/10.1090/S0002-9947-1981-0610958-6} {\bibfield
  {journal} {\bibinfo  {journal} {Trans. Am. Math. Soc.}\ }\textbf {\bibinfo
  {volume} {265}},\ \bibinfo {pages} {419} (\bibinfo {year}
  {1981})}\BibitemShut {NoStop}%
\bibitem [{\citenamefont {Stillinger}\ and\ \citenamefont
  {Torquato}(2019)}]{StillingerTorquato2019}%
  \BibitemOpen
  \bibfield  {author} {\bibinfo {author} {\bibfnamefont {F.~H.}\ \bibnamefont
  {Stillinger}}\ and\ \bibinfo {author} {\bibfnamefont {S.}~\bibnamefont
  {Torquato}},\ }\bibfield  {title} {\bibinfo {title} {Jammed hard-sphere hcp
  crystals permeated with trivacancy tunnels},\ }\href
  {https://doi.org/10.1063/1.5129458} {\bibfield  {journal} {\bibinfo
  {journal} {J. Appl. Phys.}\ }\textbf {\bibinfo {volume} {126}},\ \bibinfo
  {pages} {194901} (\bibinfo {year} {2019})}\BibitemShut {NoStop}%
\bibitem [{\citenamefont {Dehn}(1916)}]{Dehn1916}%
  \BibitemOpen
  \bibfield  {author} {\bibinfo {author} {\bibfnamefont {M.}~\bibnamefont
  {Dehn}},\ }\bibfield  {title} {\bibinfo {title} {{\"U}ber die {S}tarrheit
  konvexer {P}olyeder},\ }\href {https://doi.org/10.1007/BF01456962} {\bibfield
   {journal} {\bibinfo  {journal} {Math. Ann.}\ }\textbf {\bibinfo {volume}
  {77}},\ \bibinfo {pages} {466} (\bibinfo {year} {1916})}\BibitemShut
  {NoStop}%
\bibitem [{\citenamefont {Zachary}\ \emph {et~al.}(2011)\citenamefont
  {Zachary}, \citenamefont {Jiao},\ and\ \citenamefont
  {Torquato}}]{ZacharyJiaoTorquato2011PRL}%
  \BibitemOpen
  \bibfield  {author} {\bibinfo {author} {\bibfnamefont {C.~E.}\ \bibnamefont
  {Zachary}}, \bibinfo {author} {\bibfnamefont {Y.}~\bibnamefont {Jiao}},\ and\
  \bibinfo {author} {\bibfnamefont {S.}~\bibnamefont {Torquato}},\ }\bibfield
  {title} {\bibinfo {title} {Hyperuniform long-range correlations are a
  signature of disordered jammed hard-particle packings},\ }\href
  {https://doi.org/10.1103/PhysRevLett.106.178001} {\bibfield  {journal}
  {\bibinfo  {journal} {Phys. Rev. Lett.}\ }\textbf {\bibinfo {volume} {106}},\
  \bibinfo {pages} {178001} (\bibinfo {year} {2011})}\BibitemShut {NoStop}%
\bibitem [{\citenamefont {Klatt}\ and\ \citenamefont
  {Torquato}(2016)}]{KlattTorquato2016}%
  \BibitemOpen
  \bibfield  {author} {\bibinfo {author} {\bibfnamefont {M.~A.}\ \bibnamefont
  {Klatt}}\ and\ \bibinfo {author} {\bibfnamefont {S.}~\bibnamefont
  {Torquato}},\ }\bibfield  {title} {\bibinfo {title} {Characterization of
  maximally random jammed sphere packings. {II}. {C}orrelation functions and
  density fluctuations},\ }\href {https://doi.org/10.1103/PhysRevE.94.022152}
  {\bibfield  {journal} {\bibinfo  {journal} {Phys. Rev. E}\ }\textbf {\bibinfo
  {volume} {94}},\ \bibinfo {pages} {022152} (\bibinfo {year}
  {2016})}\BibitemShut {NoStop}%
\bibitem [{\citenamefont {Atkinson}\ \emph {et~al.}(2014)\citenamefont
  {Atkinson}, \citenamefont {Stillinger},\ and\ \citenamefont
  {Torquato}}]{AtkinsonStillingerTorquato2014}%
  \BibitemOpen
  \bibfield  {author} {\bibinfo {author} {\bibfnamefont {S.}~\bibnamefont
  {Atkinson}}, \bibinfo {author} {\bibfnamefont {F.~H.}\ \bibnamefont
  {Stillinger}},\ and\ \bibinfo {author} {\bibfnamefont {S.}~\bibnamefont
  {Torquato}},\ }\bibfield  {title} {\bibinfo {title} {Existence of isostatic,
  maximally random jammed monodisperse hard-disk packings},\ }\href
  {https://doi.org/10.1073/pnas.1408371112} {\bibfield  {journal} {\bibinfo
  {journal} {Proc. Natl. Acad. Sci. U.S.A.}\ }\textbf {\bibinfo {volume}
  {111}},\ \bibinfo {pages} {18436} (\bibinfo {year} {2014})}\BibitemShut
  {NoStop}%
\bibitem [{\citenamefont {Weeks}\ and\ \citenamefont
  {Weitz}(2002)}]{WeeksWeitz2002}%
  \BibitemOpen
  \bibfield  {author} {\bibinfo {author} {\bibfnamefont {E.~R.}\ \bibnamefont
  {Weeks}}\ and\ \bibinfo {author} {\bibfnamefont {D.~A.}\ \bibnamefont
  {Weitz}},\ }\bibfield  {title} {\bibinfo {title} {Properties of cage
  rearrangements observed near the colloidal glass transition},\ }\href
  {https://doi.org/10.1103/PhysRevLett.89.095704} {\bibfield  {journal}
  {\bibinfo  {journal} {Phys. Rev. Lett.}\ }\textbf {\bibinfo {volume} {89}},\
  \bibinfo {pages} {095704} (\bibinfo {year} {2002})}\BibitemShut {NoStop}%
\bibitem [{\citenamefont {Baake}\ \emph {et~al.}(2010)\citenamefont {Baake},
  \citenamefont {Birkner},\ and\ \citenamefont
  {Moody}}]{BaakeBirknerMoody2010}%
  \BibitemOpen
  \bibfield  {author} {\bibinfo {author} {\bibfnamefont {M.}~\bibnamefont
  {Baake}}, \bibinfo {author} {\bibfnamefont {M.}~\bibnamefont {Birkner}},\
  and\ \bibinfo {author} {\bibfnamefont {R.~V.}\ \bibnamefont {Moody}},\
  }\bibfield  {title} {\bibinfo {title} {Diffraction of stochastic point sets:
  {E}xplicitly computable examples},\ }\href
  {https://doi.org/10.1007/s00220-009-0942-x} {\bibfield  {journal} {\bibinfo
  {journal} {Commun. Math. Phys.}\ }\textbf {\bibinfo {volume} {293}},\
  \bibinfo {pages} {611} (\bibinfo {year} {2010})}\BibitemShut {NoStop}%
\bibitem [{\citenamefont {Flimmel}\ and\ \citenamefont
  {Lotz}(2026)}]{FlimmelLotz2026}%
  \BibitemOpen
  \bibfield  {author} {\bibinfo {author} {\bibfnamefont {D.}~\bibnamefont
  {Flimmel}}\ and\ \bibinfo {author} {\bibfnamefont {L.}~\bibnamefont {Lotz}},\
  }\href@noop {} {\bibinfo {title} {Decorated lattices: hyperuniformity and
  limit theorems}} (\bibinfo {year} {2026}),\ \Eprint
  {https://arxiv.org/abs/2611.20213} {arXiv:2611.20213} \BibitemShut {NoStop}%
\bibitem [{\citenamefont {Hopkins}\ \emph {et~al.}(2012)\citenamefont
  {Hopkins}, \citenamefont {Stillinger},\ and\ \citenamefont
  {Torquato}}]{Hopkins2012}%
  \BibitemOpen
  \bibfield  {author} {\bibinfo {author} {\bibfnamefont {A.~B.}\ \bibnamefont
  {Hopkins}}, \bibinfo {author} {\bibfnamefont {F.~H.}\ \bibnamefont
  {Stillinger}},\ and\ \bibinfo {author} {\bibfnamefont {S.}~\bibnamefont
  {Torquato}},\ }\bibfield  {title} {\bibinfo {title} {Nonequilibrium static
  diverging length scales on approaching a prototypical model glassy state},\
  }\href {https://doi.org/10.1103/PhysRevE.86.021505} {\bibfield  {journal}
  {\bibinfo  {journal} {Phys. Rev. E}\ }\textbf {\bibinfo {volume} {86}},\
  \bibinfo {pages} {021505} (\bibinfo {year} {2012})}\BibitemShut {NoStop}%
\bibitem [{\citenamefont {Owen}\ and\ \citenamefont
  {Power}(2011)}]{OwenPower2011}%
  \BibitemOpen
  \bibfield  {author} {\bibinfo {author} {\bibfnamefont {J.~C.}\ \bibnamefont
  {Owen}}\ and\ \bibinfo {author} {\bibfnamefont {S.~C.}\ \bibnamefont
  {Power}},\ }\bibfield  {title} {\bibinfo {title} {Infinite bar-joint
  frameworks, crystals and operator theory},\ }\href@noop {} {\bibfield
  {journal} {\bibinfo  {journal} {New York J. Math.}\ }\textbf {\bibinfo
  {volume} {17}},\ \bibinfo {pages} {445} (\bibinfo {year} {2011})}\BibitemShut
  {NoStop}%
\bibitem [{\citenamefont {Power}(2014)}]{Power2014}%
  \BibitemOpen
  \bibfield  {author} {\bibinfo {author} {\bibfnamefont {S.~C.}\ \bibnamefont
  {Power}},\ }\bibfield  {title} {\bibinfo {title} {Polynomials for crystal
  frameworks and the rigid unit mode spectrum},\ }\href
  {https://doi.org/10.1098/rsta.2012.0030} {\bibfield  {journal} {\bibinfo
  {journal} {Phil. Trans. R. Soc. A}\ }\textbf {\bibinfo {volume} {372}},\
  \bibinfo {pages} {20120030} (\bibinfo {year} {2014})}\BibitemShut {NoStop}%
\bibitem [{\citenamefont {Bezdek}\ \emph {et~al.}(1998)\citenamefont {Bezdek},
  \citenamefont {Bezdek},\ and\ \citenamefont
  {Connelly}}]{BezdekBezdekConnelly1998}%
  \BibitemOpen
  \bibfield  {author} {\bibinfo {author} {\bibfnamefont {A.}~\bibnamefont
  {Bezdek}}, \bibinfo {author} {\bibfnamefont {K.}~\bibnamefont {Bezdek}},\
  and\ \bibinfo {author} {\bibfnamefont {R.}~\bibnamefont {Connelly}},\
  }\bibfield  {title} {\bibinfo {title} {Finite and uniform stability of sphere
  packings},\ }\href {https://doi.org/10.1007/PL00009374} {\bibfield  {journal}
  {\bibinfo  {journal} {Discrete Comput. Geom.}\ }\textbf {\bibinfo {volume}
  {20}},\ \bibinfo {pages} {111} (\bibinfo {year} {1998})}\BibitemShut
  {NoStop}%
\bibitem [{\citenamefont {Maxwell}(1864)}]{Maxwell1864}%
  \BibitemOpen
  \bibfield  {author} {\bibinfo {author} {\bibfnamefont {J.~C.}\ \bibnamefont
  {Maxwell}},\ }\bibfield  {title} {\bibinfo {title} {On the calculation of the
  equilibrium and stiffness of frames},\ }\href
  {https://doi.org/10.1080/14786446408643668} {\bibfield  {journal} {\bibinfo
  {journal} {Philos. Mag.}\ }\textbf {\bibinfo {volume} {27}},\ \bibinfo
  {pages} {294} (\bibinfo {year} {1864})}\BibitemShut {NoStop}%
\bibitem [{\citenamefont {Calladine}(1978)}]{Calladine1978}%
  \BibitemOpen
  \bibfield  {author} {\bibinfo {author} {\bibfnamefont {C.~R.}\ \bibnamefont
  {Calladine}},\ }\bibfield  {title} {\bibinfo {title} {Buckminster {F}uller's
  ``{T}ensegrity'' structures and {C}lerk {M}axwell's rules for the
  construction of stiff frames},\ }\href
  {https://doi.org/10.1016/0020-7683(78)90052-5} {\bibfield  {journal}
  {\bibinfo  {journal} {Int. J. Solids Struct.}\ }\textbf {\bibinfo {volume}
  {14}},\ \bibinfo {pages} {161} (\bibinfo {year} {1978})}\BibitemShut
  {NoStop}%
\bibitem [{\citenamefont {Lubensky}\ \emph {et~al.}(2015)\citenamefont
  {Lubensky}, \citenamefont {Kane}, \citenamefont {Mao}, \citenamefont
  {Souslov},\ and\ \citenamefont {Sun}}]{LubenskyEtAl2015}%
  \BibitemOpen
  \bibfield  {author} {\bibinfo {author} {\bibfnamefont {T.~C.}\ \bibnamefont
  {Lubensky}}, \bibinfo {author} {\bibfnamefont {C.~L.}\ \bibnamefont {Kane}},
  \bibinfo {author} {\bibfnamefont {X.}~\bibnamefont {Mao}}, \bibinfo {author}
  {\bibfnamefont {A.}~\bibnamefont {Souslov}},\ and\ \bibinfo {author}
  {\bibfnamefont {K.}~\bibnamefont {Sun}},\ }\bibfield  {title} {\bibinfo
  {title} {Phonons and elasticity in critically coordinated lattices},\ }\href
  {https://doi.org/10.1088/0034-4885/78/7/073901} {\bibfield  {journal}
  {\bibinfo  {journal} {Rep. Prog. Phys.}\ }\textbf {\bibinfo {volume} {78}},\
  \bibinfo {pages} {073901} (\bibinfo {year} {2015})}\BibitemShut {NoStop}%
\end{thebibliography}
\end{document}